\documentclass[11pt,a4paper]{article}

\usepackage[T1]{fontenc}
\usepackage[utf8]{inputenc}
\usepackage[english]{babel}
\usepackage{mathptmx}

\usepackage{microtype}
\usepackage[a4paper,margin=2.2cm]{geometry}
\usepackage{amsmath,amssymb}
\usepackage{array,booktabs,tabularx}
\usepackage{graphicx}
\usepackage{tikz}
\usetikzlibrary{arrows.meta}
\usepackage{caption}
\usepackage{etoolbox}
\usepackage{enumitem}
\usepackage{placeins}
\usepackage{authblk}
\usepackage[numbers,sort&compress]{natbib}
\usepackage{xurl}
\usepackage[hidelinks]{hyperref}
\usepackage{orcidlink}

\hypersetup{
  pdftitle={Delivery Guarantees as a System Property: A Crash-Conformance Study of Transactional Outbox and Inbox Libraries for Microservices},
  pdfauthor={Serhat Har, Amar Amouri, İsmail Bütün}}

\newcolumntype{P}[1]{>{\raggedright\arraybackslash}p{0.9\dimexpr#1\relax}}
\newcolumntype{L}{>{\raggedright\arraybackslash}X}
\newcolumntype{C}{>{\centering\arraybackslash}X}
\newcolumntype{R}{>{\raggedleft\arraybackslash}X}
\setlist{topsep=3pt,itemsep=2pt,parsep=0pt}
\newcommand{\figurefonts}{%
  \renewcommand{\small}{\fontsize{9}{11}\selectfont}%
  \renewcommand{\footnotesize}{\fontsize{8}{9.5}\selectfont}%
  \renewcommand{\scriptsize}{\fontsize{7}{8}\selectfont}%
  \fontsize{10}{12}\selectfont}
\AtBeginEnvironment{tikzpicture}{\figurefonts}

\title{\bfseries\Large Delivery Guarantees as a System Property: A Crash-Conformance Study of Transactional Outbox and Inbox Libraries for Microservices}
\author[1]{Serhat Har\,\orcidlink{0009-0004-6078-8466}}
\author[2]{Amar Amouri\,\orcidlink{0000-0002-5409-5311}}
\author[3,*]{İsmail Bütün\,\orcidlink{0000-0002-1723-5741}}
\affil[1]{Department of Computer Engineering, Faculty of Computer and Information Sciences, Sakarya University, Serdivan 54050, Türkiye; \texttt{serhat.har@ogr.sakarya.edu.tr}}
\affil[2]{Academic Support Department, Abu Dhabi Polytechnic, Abu Dhabi P.O. Box 111499, United Arab Emirates; \texttt{amar.amouri@actvet.gov.ae}}
\affil[3]{Department of Software Engineering, Faculty of Computer and Information Sciences, Sakarya University, Serdivan 54050, Türkiye}
\affil[*]{Correspondence: \texttt{ibutun@sakarya.edu.tr}}
\date{}

\begin{document}
\maketitle

\begin{center}
\fbox{\begin{minipage}{0.94\textwidth}\small
This is the authors' version of the article published in \emph{Future Internet} \textbf{2027}, \emph{19}(1), 13, \href{https://doi.org/10.3390/fi0004756124}{doi:10.3390/fi0004756124}, under the Creative Commons Attribution (CC BY 4.0) license. Only the layout differs from the published version. Please cite the published article.
\end{minipage}}
\end{center}

\begin{abstract}
\noindent Microservices that change a database and notify other services through a message broker often rely on transactional outbox and inbox libraries. These libraries document at-least-once or exactly-once delivery, but the guarantee must hold across the application, library, database and broker. This paper presents an experimental conformance study of thirteen such libraries on five platforms; twelve received verdicts. A harness kills processes at random times and at selected wire-protocol steps and kills brokers, databases and relays. An oracle outside the libraries compares committed orders with consumer effects. It detected the seeded violation in all 155 valid control runs, and all observed effects belonged to committed orders. Losses occurred where a library assumed that the broker held a message it lacked, and in consumer error handling. With CAP's publisher confirms enabled, a publish returned before the confirm, and 45 of 50 messages whose frames did not reach the broker were lost. Under their defaults, Brighter and CAP lost messages although their documentation promises delivery. NServiceBus lost none in the tested cells. In six of seven follow-up cells, error-queue depth overstated the loss. A delivery guarantee is thus a property of the configured system and has to be retested when a component changes.
\end{abstract}


\section{Introduction}
\label{sec:introduction}

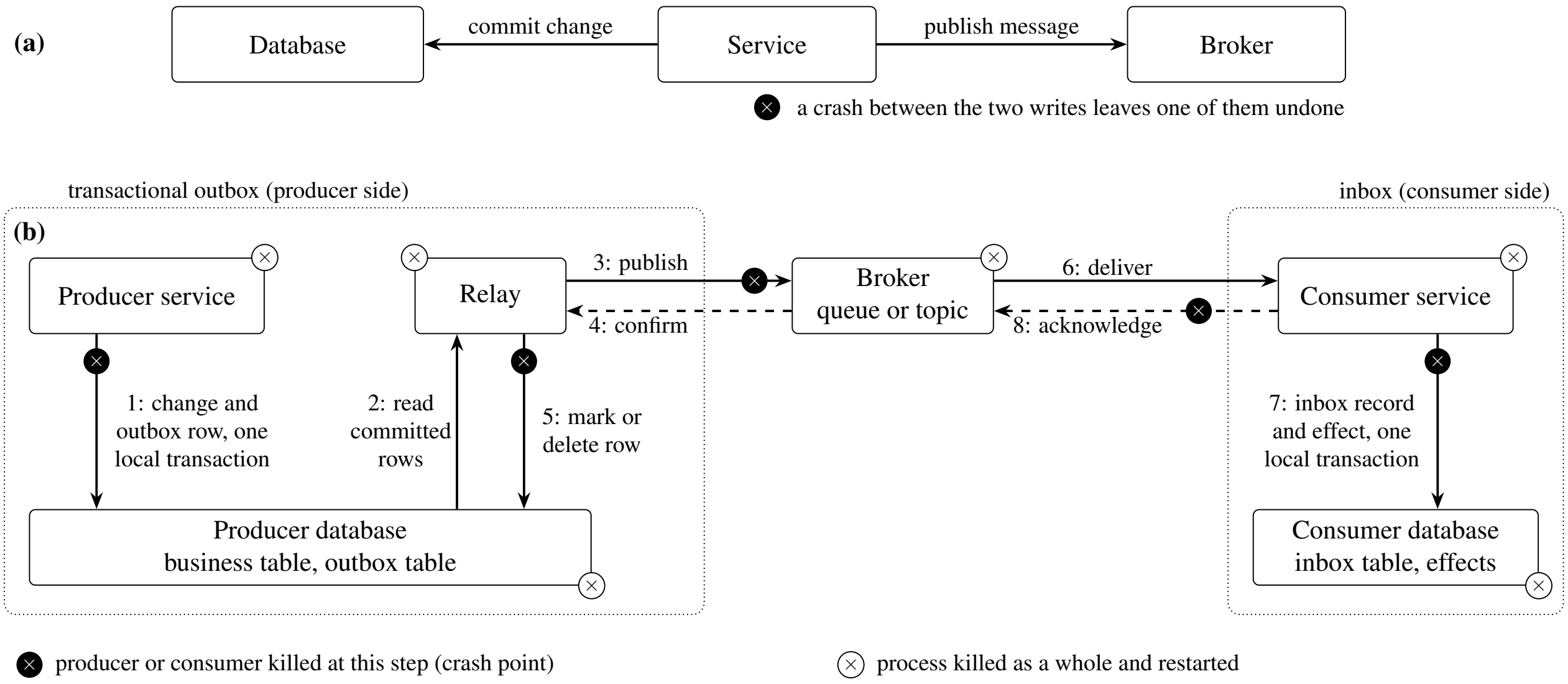
\begin{figure}[!tbp]

\centering
\resizebox{\textwidth}{!}{\begin{tikzpicture}[
  font=\small, >={Stealth[length=2mm]},
  box/.style={draw, rounded corners=2pt, align=center, minimum height=9mm, inner sep=3pt},
  fwd/.style={->, thick},
  back/.style={->, thick, dashed},
  lbl/.style={font=\footnotesize, align=center, inner sep=1.5pt},
  kp/.style={circle, fill=black, text=white, inner sep=0.6pt, font=\scriptsize},
  ko/.style={circle, draw, fill=white, inner sep=0.6pt, font=\scriptsize},
  side/.style={draw, densely dotted, rounded corners=4pt}]
\node[font=\small\bfseries] at (-1.2,4.5) {(a)};
\node[box, minimum width=30mm] (db) at (2.0,4.5) {Database};
\node[box, minimum width=26mm] (svc) at (7.6,4.5) {Service};
\node[box, minimum width=26mm] (brk) at (13.2,4.5) {Broker};
\draw[fwd] (svc) -- node[lbl, above] {commit change} (db);
\draw[fwd] (svc) -- node[lbl, above] {publish message} (brk);
\node[kp] (dw) at (7.6,3.75) {$\times$};
\node[lbl, anchor=west] at (7.9,3.75) {a crash between the two writes leaves one of them undone};
\node[font=\small\bfseries] at (-1.2,2.25) {(b)};
\draw[side] (-1.5,2.55) rectangle (6.85,-2.3);
\node[lbl, anchor=south west] at (-0.8,2.55) {transactional outbox (producer side)};
\draw[side] (13.1,2.55) rectangle (17.1,-2.3);
\node[lbl, anchor=south east] at (17.0,2.55) {inbox (consumer side)};
\node[box, minimum width=28mm] (prod) at (0.2,1.5) {Producer service};
\node[box, minimum width=18mm] (relay) at (4.3,1.5) {Relay};
\node[box, minimum width=24mm] (broker) at (9.1,1.5) {Broker\\queue or topic};
\node[box, minimum width=28mm] (cons) at (15.1,1.5) {Consumer service};
\node[box, minimum width=67mm] (pdb) at (2.15,-1.5) {Producer database\\business table, outbox table};
\node[box, minimum width=34mm] (cdb) at (15.1,-1.5) {Consumer database\\inbox table, effects};
\draw[fwd] (-0.4,0 |- prod.south) -- node[lbl, right, xshift=1.5mm, pos=0.55] {1: change and\\outbox row, one\\local transaction} (-0.4,0 |- pdb.north);
\draw[fwd] (3.9,0 |- pdb.north) -- node[lbl, left, pos=0.45] {2: read\\committed\\rows} (3.9,0 |- relay.south);
\draw[fwd] (4.7,0 |- relay.south) -- node[lbl, right, xshift=1.5mm, pos=0.55] {5: mark or\\delete row} (4.7,0 |- pdb.north);
\draw[fwd] ([yshift=1.8mm]relay.east) -- node[lbl, above, pos=0.33] {3: publish} ([yshift=1.8mm]broker.west);
\draw[back] ([yshift=-1.8mm]broker.west) -- node[lbl, below, pos=0.68] {4: confirm} ([yshift=-1.8mm]relay.east);
\draw[fwd] ([yshift=1.8mm]broker.east) -- node[lbl, above, pos=0.4] {6: deliver} ([yshift=1.8mm]cons.west);
\draw[back] ([yshift=-1.8mm]cons.west) -- node[lbl, below, pos=0.67] {8: acknowledge} ([yshift=-1.8mm]broker.east);
\draw[fwd] (15.6,0 |- cons.south) -- node[lbl, left, xshift=-1.5mm, pos=0.55] {7: inbox record\\and effect, one\\local transaction} (15.6,0 |- cdb.north);
\node[kp] at (-0.4,0.72) {$\times$};
\node[kp] at ([yshift=1.8mm]7.45,0 |- relay.east) {$\times$};
\node[kp] at (4.7,0.72) {$\times$};
\node[kp] at (15.6,0.72) {$\times$};
\node[kp] at ([yshift=-1.8mm]12.75,0 |- cons.west) {$\times$};
\node[ko] at (prod.north east) {$\times$};
\node[ko] at (relay.north west) {$\times$};
\node[ko] at (broker.north east) {$\times$};
\node[ko] at (cons.north east) {$\times$};
\node[ko] at (pdb.south east) {$\times$};
\node[ko] at (cdb.south east) {$\times$};
\node[kp] at (-1.2,-2.9) {$\times$};
\node[lbl, anchor=west] at (-0.95,-2.9) {producer or consumer killed at this step (crash point)};
\node[ko] at (8.6,-2.9) {$\times$};
\node[lbl, anchor=west] at (8.85,-2.9) {process killed as a whole and restarted};
\end{tikzpicture}}

\caption{The two patterns and the places where the study injects crashes. (\textbf{a}) A dual write: a service changes its database and publishes a message in two separate steps. (\textbf{b}) The reference architecture of the transactional outbox and the inbox, with the eight steps that Section~\ref{sec:terms} describes. Solid arrows are the steps of the two patterns, and dashed arrows are acknowledgments. Filled crosses mark the steps at which a proxy kills the producer or the consumer (the crash points of Section~\ref{sec:faultmodel}). Open crosses mark the processes that the harness kills as a whole and restarts: the applications at random times, the broker, the database server and a relay that runs as its own process.}
\label{fig:patterns}

\end{figure}

When a business service in a microservice architecture updates its database, it often sends a message to other services about the change. The message travels through a message broker, a server that stores messages in a queue or topic from which the receiving services, the consumers, read them. The two writes, to the database and to the broker, happen in different systems, in separate transactions. A crash between the writes can leave the two systems inconsistent: the change is committed and no message exists, or a message exists for a change that was never committed (Figure~\ref{fig:patterns}a). Kleppmann et al.\ discuss non-atomic writes in log-based event processing and state that exactly-once processing requires an atomic commit protocol between the processor and the storage system \cite{Kleppmann2019}.

Helland argued that transactional enqueuing of messages, that is, enqueuing a message as part of the database transaction that makes the change, is essential \cite{Helland2007}. A study on data management in microservices found that practitioners rely on message brokers without a distributed commitment protocol, that is, without a transaction that spans the database and the broker. The study identifies the lack of workable abstractions for transactional queuing as an open problem \cite{Laigner2021}. Two patterns address this problem with local transactions, each of which involves a single database (Figure~\ref{fig:patterns}b). With a transactional outbox, the producing service writes the outgoing message as a row of an outbox table in the same local transaction as its business change, for example the insertion of an order. A relay then reads the committed rows and publishes them to the broker, and it keeps each row until its publication has completed. With an inbox, or idempotent consumer, the consuming service records the identifier of each processed message in the same local transaction as the effect of that message, so that it recognizes the message when it is delivered again \cite{Helland2007,Roohitavaf2019}. The outbox thus guards the producer side against a lost message, and the inbox guards the consumer side against a repeated effect.

Libraries implement one or both patterns and describe their delivery guarantees as at-least-once, where every message arrives and some arrive more than once, or as exactly-once, where every message takes effect once. Whether such a guarantee holds depends on the order of the library's steps, on the broker's acknowledgments and on how long the records of processed messages are retained. A crash can occur between any two steps. The library states the guarantee, but meeting it depends on the transport client, the broker, the database and the relay, and on how they are configured together.

Madni et al.\ trace many undesirable outcomes in systems engineering to unexpected side effects of unknown interactions and change cascades among interdependent subsystems \cite{Madni2020}. A cloud application built from microservices has these dependencies: an order committed by one service has to take effect in every service that depends on it. We therefore treat the delivery guarantee as a property of a system whose boundary includes the applications, the library, the broker, the database and their configuration, and we observe it from outside that boundary.

According to Laigner et al., practitioners use these patterns but seem unfamiliar with the guarantees that messaging technologies provide, and the authors call for a systematic characterization of those guarantees \cite{Laigner2026}. Formal work proves properties of recovery policies for dual writes in abstract models \cite{Andreakis2026}. Crash-consistency testing has been applied to file systems and their applications \cite{Pillai2014,Mohan2018}. In the searches described in Section~\ref{sec:related-work}, we found no measurement of deployed outbox and inbox libraries under crashes. This paper reports such a measurement. We run thirteen libraries, each with a broker and a database, kill their processes at random times and at selected steps of the two patterns, kill brokers, databases and relays, and let deduplication windows expire. From outside the system, we compare what the producer committed with what the consumer applied. The measurement answers four research questions.

\begin{description}
\item[RQ1 (delivery)] Does every committed business transaction eventually take effect at the consumer, and does every observed effect belong to a committed transaction?
\item[RQ2 (deduplication)] With the inbox or deduplication enabled, is the business effect of each message applied at most once?
\item[RQ3 (documentation)] Is each violation a documented weakness, a contradiction of an explicit guarantee, or an undocumented behavior?
\item[RQ4 (liveness)] How long does the system take to drain its pending messages after a workload with crashes?
\end{description}

The four questions follow from what a delivery guarantee asserts. Exactly-once processing decomposes into at-least-once delivery and the absence of unsafe behavior \cite{Andreakis2026}. RQ1 asks for the first part and for the absence of effects without a committed order, and RQ2 asks for the absence of duplicate effects. A missing effect can be declared lost only when the system has finished its pending work, so RQ4 asks how long that takes. RQ3 relates each violation to the library's documentation, because conformance is judged against what was promised. Throughput, latency, network partitions and security attacks lie outside these questions, and the order of effects is reported only descriptively. Section~\ref{sec:stats} states what the number of runs and kills behind each answer can show.

The questions were set before the measured runs in a study protocol (pre-registered, Section~\ref{sec:method}). That protocol states RQ1 for the producer and its published messages, and RQ4 for the time after a crash. The oracle answers RQ1 from the consumer's effects, which show a loss whether it arises at the producer, in transit or in the consumer, and the harness measures the drain after the workload ends. Both questions are stated here in these observable forms.

The answers locate the failures at two places. In the six libraries tested at the producer's database steps, no loss was attributable to the kills at these steps. Losses occurred in transit, where a library treated a message as delivered before the broker held it durably, and in the consumer's default error handling. The point at which the guarantee is observed also matters. After 25 relay kills in five runs, Debezium had published 2300 extra records to its Kafka topic, the named log from which consumers read, yet each committed order had one observed effect at the consumer. The same runs thus break exactly-once publication at the topic and keep exactly-once effects at the consumer. The guarantee of an outbox library includes its transport configuration, its error handling and the point at which it is observed, and documentation that omits these conditions overstates it.

This study makes three contributions.
\begin{itemize}
\item A system-level measurement of thirteen outbox and inbox libraries under crashes, each deployed with a RabbitMQ, Kafka or NATS JetStream broker and a PostgreSQL or SQL Server database. Twelve of them received verdicts: the outcome of the oracle in the valid runs of each tested configuration (loss, duplicate effects, effects without a committed order, or none) and the classification of that outcome against the documentation. The thirteenth, Dapr, was stopped by a rule of the protocol. The measurement found a library that marks a message as succeeded before the broker confirms it, although its publisher-confirm setting is on, and the library code confirms this defect. It also found two defaults that contradict their documentation. A follow-up matched the lost orders of seven cells, order by order, to the dead letters of their runs, the messages that the libraries had moved to an error queue, and showed that the depth of an error queue overstated the number of missing orders in six of its seven cells. Earlier statements about the guarantees of these patterns rest on design analysis, proofs in abstract models or developer perception (Section~\ref{sec:related-work}).
\item A measurement method that combines random kills, deterministic kills at wire-protocol steps selected through proxies, and broker and database restarts. Its oracle compares two ledgers kept outside the libraries, and every subject has controls with known violations that the oracle must detect. Fault-injection tools for microservices place faults at request--response calls, and one names message queues as future work \cite{Flipse2026}; this study's crash points are steps of the database and broker wire protocols.
\item A pre-registered protocol and a claim catalog that pairs each documented guarantee with its quotation, version and test. The findings are classified into four tiers by their relation to the documentation and by their mechanism, and the published harness, cell files, run records and tables regenerate every reported number. Each verdict can therefore be traced to a run record and, where the documentation makes a statement, to the quoted sentence.
\end{itemize}

Taken together, the contributions place the guarantee in the configuration of the composed system: they name the transport settings, error-handling policies and version changes that a dependability argument has to cover.

The study was motivated by a gap between use and evidence. Practitioners use these patterns but seem unfamiliar with the guarantees that messaging technologies provide \cite{Laigner2026}, and a lost message is an order that the service accepted and that never takes effect downstream. The results serve three groups. Practitioners obtain the settings that reduced or removed loss in the tested cells, and one case, Brighter, in which the tested settings did not remove it. Library maintainers obtain a loss located in the code of one library and a crash-point test that detects it after an upgrade of the transport client. Researchers obtain a harness, an oracle and run records that can be reused for other libraries and faults.

The remainder of the paper is organized as follows. Section~\ref{sec:background} defines the terms and the reference architecture, and Section~\ref{sec:related-work} compares the study with earlier work. Section~\ref{sec:method} describes the subjects, faults, oracle and protocols. Section~\ref{sec:results} reports the results, Section~\ref{sec:discussion} discusses them, Section~\ref{sec:threats} states the threats to validity, and Section~\ref{sec:conclusion} concludes.

\section{Background}
\label{sec:background}

\subsection{Terms and Reference Architecture}
\label{sec:terms}

This section fixes the terms and the reference architecture that the rest of the paper uses. A \emph{local transaction} is a transaction of a single database. A \emph{distributed transaction} would commit a change in the database and the acceptance of a message by the broker atomically, and the two patterns are used where no such transaction is available. The \emph{broker} stores messages in a \emph{queue} or in a \emph{topic}, a named log, from which the consumers read them. The \emph{producer} is the service that commits a business change and has a message about it published. The \emph{consumer} is the service that receives the message and applies its \emph{effect}, the change that the message causes in the consumer's database.

Figure~\ref{fig:patterns}b shows the reference architecture as eight steps. (1) The producer commits the business change and an \emph{outbox} row that holds the outgoing message in one local transaction. (2) The \emph{relay} reads the committed rows. (3) The relay publishes each message to the broker. (4) The broker acknowledges the publication, which in RabbitMQ is the publisher confirm (Section~\ref{sec:confirms}). (5) The relay marks or deletes the row. (6) The broker delivers the message to the consumer. (7) The consumer commits an \emph{inbox} record with the identifier of the message and the effect in one local transaction. (8) The consumer acknowledges the delivery, and the broker \emph{redelivers} a message for which it has received no acknowledgment. Steps 1 to 5 form the transactional outbox, and steps 7 and 8 the inbox, or idempotent consumer.

The thirteen subjects of the study (Section~\ref{sec:subjects}) instantiate this architecture and differ in six respects. (i) The relay runs inside the producer process, as a separate change data capture process (Section~\ref{sec:cdc}) or, for Dapr, in a sidecar process beside the application. (ii) After a publication the relay marks the row, deletes it, or leaves it and advances a stored position, as the change data capture relays do. (iii) The relay waits for the acknowledgment of step 4 before it performs step 5, or it does not. (iv) The inbox record is written in the same local transaction as the effect, in a separate one, or not at all. (v) The inbox is provided by the library or written in the subject application. (vi) Inbox records are kept without a time limit or for a \emph{deduplication window}, after which they are removed.

The study injects crashes at these steps. A \emph{crash point} is a step at which a proxy kills the producer or the consumer when the corresponding message of the database or broker wire protocol, the message format between an application and its database or broker, passes (Section~\ref{sec:faultmodel}). The filled crosses in Figure~\ref{fig:patterns}b mark the steps with crash points, which Section~\ref{sec:faultmodel} names for each subject, and the open crosses mark the processes that the harness kills as a whole.

The outcome is read from two \emph{ledgers} outside the libraries. The producer's business transaction writes each committed order to the source ledger, and that of the consumer writes one row per applied effect to the effect ledger (Section~\ref{sec:oracle}). An order without an effect row after the system has finished its pending work is a \emph{loss}, and a second effect row for an order is a \emph{duplicate effect}. A \emph{dead letter} is a message that a library has moved to an \emph{error queue} or a failed-state table, where it stays until an operator acts. A \emph{cell} is one tested combination of subject, configuration and fault (Section~\ref{sec:cells}). A \emph{verdict} is either the oracle's outcome in the valid runs of a cell (loss, duplicate effects, effects without a committed order, or none) or its classification against the library's documentation (Section~\ref{sec:classification}).

\subsection{Outbox, Inbox and Delivery Semantics}

When the relay of an outbox is correct, two properties follow. First, a committed change eventually produces a published message, because its row remains until publication has completed. This property is at-least-once publication. Second, a message exists only for a committed change, because only a committed transaction leaves a row. What a crash of the relay causes depends on the order of its steps. If the relay crashes after publishing a message and before marking or deleting its row, that is, between steps 3 and 5, the message is published again after the restart. The work of da Palma Pereira and Rito Silva describes the marking step as atomic after successful delivery to the broker and leaves a failure between delivery and marking outside its analysis \cite{Pereira2026}.

In Helland's description of an inbox, the recipient remembers that a message has been processed. A message that is consumed but still unacknowledged at a failure, that is, at a failure between steps 7 and 8, would otherwise be processed again after the failure \cite{Helland2007}. Recognition requires that the identifier is stored atomically with the effect, as Roohitavaf et al.\ demand of their target design \cite{Roohitavaf2019}. Libraries that bound the storage of identifiers keep them for a deduplication window, and a message redelivered after the window has closed is processed again. The examples that Andreakis gives for retention periods range from five minutes to one day \cite{Andreakis2026}.

A broker that keeps an accepted message until a consumer acknowledges it, and redelivers it otherwise, provides at-least-once delivery for the messages it has accepted. Each accepted message arrives, and some arrive more than once. Laigner et al.\ note that under at-least-once delivery a microservice has to be idempotent, because the same event can reach it twice \cite{Laigner2025}. Idempotence is a property of the receiver, however, and an idempotence-consistent application may execute a database operation more than once \cite{Ding2023}.

Andreakis decomposes exactly-once into at-least-once delivery and the absence of unsafe behavior. The same work rejects the blanket statement that exactly-once cannot be achieved: it proves exactly-once results at stated frontiers, given conditions that a deployed system can meet \cite{Andreakis2026}. The oracle in this study uses the same decomposition (Section~\ref{sec:oracle}).

\subsection{Publisher Confirms and Message Persistence}
\label{sec:confirms}

A publisher confirm is the broker's acknowledgment that it has accepted a published message (step 4). RabbitMQ sends it once every queue to which the message is routed has accepted the message. For a persistent message in a durable queue, acceptance includes writing the message to disk, which RabbitMQ does in batches every few hundred milliseconds \cite{RabbitMQConfirms}. A message published as transient is discarded when the broker restarts, even in a durable queue \cite{RabbitMQQueues}. With confirms off, a successful publish call tells the caller that the client has taken the message for sending, and the state of the broker stays unknown to the caller. A crash before the broker accepts the message, or a broker restart before it writes the message, can therefore lose the message even though the producer has committed its state and marked the outbox row. Whether a library waits for confirms, and whether the setting is on by default, is part of what the library guarantees.

\subsection{Change Data Capture Relays}
\label{sec:cdc}

A change data capture (CDC) relay reads the database's transaction log instead of polling the outbox table. A connector converts committed changes of the outbox table into messages in commit order. A relay of this kind resumes from a stored position after a restart, so a change can be emitted again if the position is stored after emission. The study tests CDC relays in a secondary group of subjects (Section~\ref{sec:method}).

\subsection{The System Under Test and Its Boundary}
\label{sec:boundary}

We treat each deployment as a system with an explicit boundary. Inside the boundary are the producer and consumer applications, the outbox and inbox library with its transport client, the databases and the broker. The change data capture relay, where one is used, and the settings and error-handling policies that connect these parts belong to the system as well. The environment acts on the system through process kills, broker, database and relay restarts, and an expiring deduplication window. The guarantee is observed from outside the boundary, by an oracle that reads only the two ledgers written by the business transactions (Section~\ref{sec:oracle}).

Terms such as resilience and reliability carry many meanings, and a meta-review of 88 reviews on sociotechnical system resilience found 484 different conceptualizations \cite{Vert2026}. This study therefore states the delivery guarantee operationally, as three relations between the two ledgers: every committed order takes effect, each order takes effect at most once, and every effect belongs to a committed business transaction.

\section{Related Work}
\label{sec:related-work}

This section compares the study with earlier work in the terms of Section~\ref{sec:terms}. Table~\ref{tab:comparison} summarizes the closest works by their object, by their evidence and the place of their faults, by what they observe, and by their limit with respect to this study. Each of the first four subsections ends with the limits of its group. Statements about what the literature lacks rest on the works we read and on the searches described at the end of the section.

\begin{table}[!tbp]

\caption{Comparison of the closest earlier works with this study. Evidence and fault: the kind of evidence and, where faults are injected, their place. Observation: what the work reads to judge an outcome. Limit: the limit with respect to the question of this study, whether a deployed outbox or inbox library loses or duplicates effects under crashes. Steps as in Figure~\ref{fig:patterns}b.}
\label{tab:comparison}
\footnotesize

\setlength{\tabcolsep}{4.5pt}
\begin{tabularx}{\linewidth}{@{}P{3.3cm}P{3.3cm}LP{3.3cm}P{2.8cm}@{}}
\toprule
\textbf{Work} & \textbf{Object} & \textbf{Evidence and Fault} & \textbf{Observation} & \textbf{Limit} \\
\midrule
Andreakis \cite{Andreakis2026}; Roohitavaf et al.\ \cite{Roohitavaf2019} & Dual-write recovery from a commit log; LogPlayer & Proofs in Isabelle/HOL; a TLA+ model with bounded failures & Duplicate and lost effects in the model & Models; no deployed library \\ \addlinespace[2pt]
Ding et al.\ \cite{Ding2023} & 27 serverless applications & A sound but incomplete verifier; no fault injected & Idempotence verified per application & No messaging library \\ \addlinespace[2pt]
Pillai et al.\ \cite{Pillai2014}; Mohan et al.\ \cite{Mohan2018} & File systems and applications on them & Generated post-crash states; crashes only after persistence points & Disk state after the crash & Storage layer only \\ \addlinespace[2pt]
Zheng et al.\ \cite{Zheng2014}; Sun et al.\ \cite{Sun2022} & Eight databases; Kubernetes controllers & Simulated power faults; crashes between two state updates & Transaction properties after recovery; cluster state & No messaging between services \\ \addlinespace[2pt]
Khan \cite{Khan2026} & Five workflow frameworks & A machine-checked contract; SIGKILL around persistence operations in some probes & A ledger of external effects & Message delivery outside its contract \\ \addlinespace[2pt]
Kingsbury and Alvaro \cite{Kingsbury2020}; Kingsbury \cite{Kingsbury2025} & Database transaction histories; a NATS JetStream cluster & Faults injected into the clusters & Isolation anomalies; lost acknowledged writes & No library above the broker \\ \addlinespace[2pt]
Meiklejohn et al.\ \cite{Meiklejohn2021}; Flipse et al.\ \cite{Flipse2026} & Microservices with request--response calls & Errors and timeouts at call sites; network faults through proxies & Behavior of the services & Queues left out or named as future work \\ \addlinespace[2pt]
Vogel et al.\ \cite{Vogel2024} & Three stream processors & Worker pods killed & Recovery from the fault & Output correctness as future work \\ \addlinespace[2pt]
Das \cite{Das2026} & Two consumer settings of NATS JetStream & Violations provoked through the settings; one node kill & Counters of the broker & No consumer crash; effects not counted \\ \addlinespace[2pt]
Štefanko et al.\ \cite{Stefanko2019}; Dürr et al.\ \cite{Durr2022} & Saga frameworks and technologies & A load test with business-level failures; a qualitative evaluation & Completed orders against requests & No crash; cause of the excess untested \\ \addlinespace[2pt]
Laigner et al.\ \cite{Laigner2025}; Maharjan et al.\ \cite{Maharjan2023}; Chy et al.\ \cite{Chy2023} & A microservice benchmark; message queues & Benchmark workloads; no fault injected & Throughput and latency & Persistence and fault tolerance left out \\
\midrule
This study & Thirteen outbox and inbox libraries, each with a broker and a database & Process kills at steps 1, 3, 5, 7 and 8 and at random times; broker, database and relay kills; expired deduplication windows & Two ledgers outside the libraries & Crash faults and one timing fault; five runs per cell \\
\bottomrule
\end{tabularx}

\end{table}

\subsection{Models and Proofs of Delivery Properties}

Systems engineering locates many failures in the interactions between parts rather than in the parts themselves. Madni et al.\ name unknown interactions, change cascades and conflicts between resilience mechanisms introduced at different levels \cite{Madni2020}, in the approach of Dunbar et al.\ a check across subsystem and system models can find an inconsistency even when each analysis team believes its own analysis is correct \cite{Dunbar2024}, and Song et al.\ estimate the reliability of a web service composition with a Markov model \cite{Song2020}. These works analyze models of systems, whereas Gong et al.\ test an implemented system, a control architecture for agentic finance, with predefined attack fixtures and present the results as conformance tests, distinct from field estimates \cite{Gong2026}. This study combines the system-level view of the model-based works with the conformance testing of Gong et al.

For event-driven microservices, Braun et al.\ note that the transactional outbox gives no guidance on the consistency anomalies that may emerge, and they find no empirical study of engineering methods for eventually consistent data \cite{Braun2021}. The literature review of Bação and Guerreiro on consistency in event-driven microservices leaves the outbox and inbox patterns and messaging libraries outside its scope \cite{Bacao2026}. Pardon et al.\ argue informally that restoring a backup of a microservice architecture can lose or duplicate events \cite{Pardon2018}. Da Palma Pereira and Rito Silva apply the transactional outbox in a simulator and leave stable command identifiers for exactly-once idempotency as future work \cite{Pereira2026}, and Daraghmi et al.\ evaluate a saga enhancement with load tests and business-level failures such as a failed payment \cite{Daraghmi2022}.

Formal work establishes delivery properties in models. Andreakis analyzes dual-write recovery from a commit log in Isabelle/HOL and shows that any recovery policy that reads only the source-side state produces duplicate or lost effects, and that in a deterministic deliver-then-checkpoint protocol crash timing alone can produce two receiver states that look identical locally \cite{Andreakis2026}. LogPlayer of Roohitavaf et al.\ delivers log entries exactly once if each target stores the entry index atomically with consuming the entry, which the authors check in a TLA+ model of one target with bounded messages and failures and an abstracted network \cite{Roohitavaf2019}. Ding et al.\ verify idempotence for stateful serverless applications \cite{Ding2023}.

In this group the steps of the reference architecture are transitions of a model or design advice. No work in it executes a deployed outbox or inbox library or injects a crash between two steps of a running relay or consumer, so a proved property holds for a library only as far as the library and its configuration match the model.

\subsection{Crash Testing of Storage, Databases and Frameworks}

Crash-consistency testing has concerned storage systems and the applications built on them. Pillai et al.\ check eleven applications against models of file-system persistence by generating possible post-crash states instead of killing processes \cite{Pillai2014}, and Mohan et al.\ generate all workloads within a bound and crash the file system only after persistence points \cite{Mohan2018}; both describe their testing as incomplete. Zheng et al.\ inject simulated power faults into eight databases and test atomicity, consistency, isolation and durability after recovery, which seven of the eight violated \cite{Zheng2014}. Sun et al.\ crash Kubernetes controllers between two state updates and compare the cluster state with a fault-free reference run \cite{Sun2022}. The last two studies place faults at chosen steps and judge the outcome by an oracle outside the system, as this study does for messaging libraries.

Khan checks the checkpoint, interrupt and resume semantics of five workflow frameworks against a machine-checked contract, and some of its probes kill the process around a persistence operation \cite{Khan2026}. That study records external effects in a ledger outside the framework's state and observes that an effect can appear twice in that ledger while the state that the framework exposes still looks consistent. We adopt the same separation of ledgers. Beldi provides exactly-once semantics for stateful serverless workflows, and its evaluation concerns performance \cite{Zhang2020}.

Elle infers isolation anomalies from histories of database transactions; it relies on unique written values, reports indeterminate operations separately and uses Jepsen to inject network and node faults \cite{Kingsbury2020}. We borrow three of its practices: a unique identifier for every order, a separate category for undecidable outcomes, and known anomalies as controls, as Elle's own test suite produces them. Kim combines implementation-level model checkers with consistency oracles for distributed key-value stores and reports consistency violations that stem from actual defects in the coordination service ZooKeeper \cite{Kim2024}.

In this group the crashes fall at persistence points and state updates of file systems, databases, controllers and workflow frameworks, and none falls between the steps of an outbox relay or of an inbox. The outcomes are post-crash states and transaction histories of one system, while a delivery guarantee concerns the effect of a message at another service.

\subsection{Fault Injection in Microservices and Distributed Systems}

The fault-injection studies of microservices target request--response calls. Filibuster injects errors and timeouts at the remote call sites of services that communicate over the Hypertext Transfer Protocol (HTTP) \cite{Meiklejohn2021}. Reynard injects network faults through a reverse proxy beside each service, and with it the authors found a previously unknown state-divergence bug in an industrial system. They leave message queues as future work, because the binary protocols of queues are beyond Reynard's proxies and completion is harder to detect when communication is asynchronous \cite{Flipse2026}.

Other studies judge a system by request-level measures or by its logs. Aderaldo et al.\ inject HTTP abort faults into retry and circuit-breaker experiments and name the absence of an explicit test oracle as a significant challenge in assessing resilience \cite{Aderaldo2025}. Soldani et al.\ explain cascading failures from service logs, which stay incomplete when an instance crashes before flushing them \cite{Soldani2025}, and Šimon et al.\ compare Docker Swarm, Kubernetes and Proxmox by service recovery time, transfer rate and failed calls \cite{Simon2023}.

Studies of failures in distributed systems motivate the crash points and the outcome measures of this study. Gao et al.\ find, in 103 bugs in the crash recovery of four distributed systems, that the moment at which a node crashes or reboots matters for reproducing them \cite{Gao2018}, which supports crash points at wire-protocol steps in addition to random kills. Vogel et al.\ kill worker pods to compare how three stream processors recover from faults and leave output correctness under failures as future work \cite{Vogel2024}; this study measures that correctness as missing and duplicate effects. Alquraan et al.\ analyze 136 network-partition failures in 25 systems, among them Kafka, RabbitMQ and ActiveMQ, and find most of them silent and catastrophic \cite{Alquraan2018}, and Wu et al.\ find bugs that partial failures trigger in large distributed systems, including Kafka and ZooKeeper \cite{Wu2024}.

In this group the faults fall at request--response calls, at nodes or at network links, and the tools for microservices leave message queues out or name them as future work. The outcome is judged by responses, logs or recovery time, none of which shows whether a message published in step 3 took effect in step 7.

\subsection{Empirical Studies of Messaging}

The benchmarks of microservice and event-driven systems measure throughput and latency. Pantelic et al.\ compare SQL and NoSQL persistence in containerized microservices by latency, throughput and resource use \cite{Pantelic2026}. Laigner et al.\ define an online-marketplace benchmark with seven data-management criteria and state that the criteria lie outside their performance investigation \cite{Laigner2025}. Maharjan et al.\ list persistence and fault tolerance as metrics for future work \cite{Maharjan2023}, and Chy et al.\ measured their Artemis latency with on-disk persistence turned off \cite{Chy2023}; persistence is the setting that decided several losses in this study. Raptis et al.\ evaluate the Apache Kafka layer of a smart-city data platform and report a data loss rate of zero for two of its data-flow components in the first integration tests \cite{Raptis2023}.

Two studies of saga frameworks address duplicates. Štefanko et al.\ observe more completed orders than requests in one configuration of four Java saga frameworks and attribute the excess, without testing it, to redelivery \cite{Stefanko2019}. Dürr et al.\ report that most of the four saga technologies they evaluate detect and ignore duplicated messages by default \cite{Durr2022}. Duplicate publication by CDC relays is unmeasured in these works. This study measures it for Debezium and the Eventuate CDC reader, as published records on the topic and as duplicate effects at the consumer.

Configuration is a known source of violations. For data stores, Diogo et al.\ compare the consistency models of five NoSQL databases, including the model that each provides by default, and propose an empirical evaluation of these configurations as future work \cite{Diogo2019}. Das reports that two consumer settings of NATS JetStream, the acknowledgment wait and the maximum number of pending messages, can silently violate at-least-once processing, and builds a detector that polls the JetStream management API \cite{Das2026}. Our NATS JetStream axis varies the acknowledgment wait. Kingsbury reports that NATS JetStream 2.12.1 can lose acknowledged writes under coordinated power failures or an operating-system crash combined with delays. One cause is that by default it flushes to disk every two minutes, a risk that NATS then documented \cite{Kingsbury2025}. The report concerns a broker cluster, and it shows the pattern that this study finds in outbox libraries, a default that is weaker than the documented guarantee.

In this group the works that inject faults target a broker or the settings of its consumers, and the works on frameworks inject no crash. None of them reads an effect ledger at the consumer under crashes, so a loss or a duplicate effect that arises in a library above the broker lies outside their observation.

\subsection{Position of This Study}

Laigner et al.\ call for a systematic characterization of the guarantees of messaging technologies \cite{Laigner2026}, and this study answers it for outbox and inbox libraries. The works above describe the guarantees of messaging patterns through design analysis, proofs in abstract models or developer perception, and those that inject faults address other layers, from storage and databases to broker clusters and request--response calls.

Against this background, the study adds the following, to our knowledge and within the searches described below. It measures deployed outbox and inbox libraries as parts of a running system, and the measurement locates specific causes: a publish call that returns before the broker's confirm, a loss at the publish step that occurs with RabbitMQ and not with Kafka for the same libraries, and error queues that hold more orders than were lost. It places crashes at steps of the database and broker wire protocols, which the fault-injection tools for microservices leave out, and its two crash-point variants separate a loss that requires the frame to be lost in transit from one that occurs although the broker received the frame. It judges each outcome by an oracle that reads only two ledgers outside the libraries and that detected the seeded violation in every valid control run, and it classifies each outcome against a catalog of quoted documentation claims.

We checked this gap with three searches. Crossref and arXiv were searched for 2025 and 2026 with terms including outbox, inbox pattern, idempotent consumer, exactly-once with microservices, and message broker with crash. The same sources, searched without a date limit for outbox and idempotent-consumer terms, returned design descriptions of the pattern and the dual-write analysis cited above. A web search in November 2026 used fault-injection, crash-recovery and stream-processing terms. At the start of the study we also screened the published Jepsen analyses and read fourteen issue reports of MassTransit, Wolverine, CAP and Spring Modulith, which describe single cases. None of these sources contains a measurement of deployed outbox or inbox libraries under crash injection.

\section{Materials and Methods}\label{sec:method}

\subsection{Design Overview}
\label{sec:design}

The study runs the same workload against each library under several fault families and configurations, and it compares what the producer committed with what the consumer applied. A \emph{study protocol} is the document that fixes, before the runs it governs, the cells (Section~\ref{sec:cells}), the hypotheses, the rules that turn observations into verdicts and the number of runs. We write \emph{protocol} for a study protocol and \emph{wire protocol} for the message formats of PostgreSQL, of the Advanced Message Queuing Protocol (AMQP) and of Kafka. A protocol is \emph{frozen} when its files are committed to the study's repository before its first official run. Freezing is meant to keep cells, hypotheses and verdict rules from being chosen after the official outcomes are known. In this paper, \emph{pre-registered} means frozen in this way, without a deposit in an external registry: the artifact~\cite{Har2026} carries the frozen files and their hashes, while the times of the freezes rest on the commit history of the study's repository and on the run records. The study has seven protocols with 214 cells. Protocol 1 is the confirmatory one and holds the hypotheses and 186 cells. Protocol 2 reruns four cells that protocol 1 left without a verdict. Protocols 3 to 7 are exploratory follow-ups with 24 cells, each frozen before its own official runs and reported apart (Section~\ref{sec:versions}).

Runs are of four kinds. An \emph{official run} belongs to a frozen protocol and enters the results. A \emph{smoke run} is a short run, typically of 200 orders, with or without kills, that checks whether a subject starts, produces, consumes and drains. \emph{Pilot runs} execute planned cells before a freeze to expose defects of the harness, and \emph{calibration runs} set kill schedules and timing. The last three kinds enter no result. The official runs use two Linux hosts (Section~\ref{sec:repro}). The calibration runs and most smoke and pilot runs used an x86-64 cloud machine, and further pilot and smoke runs were made on the arm64 host before the freezes.

\begin{figure}[!tbp]
\centering
\resizebox{\textwidth}{!}{\begin{tikzpicture}[
  font=\small, >={Stealth[length=2mm]},
  box/.style={draw, rounded corners=2pt, align=center, minimum height=9mm, inner sep=3pt},
  px/.style={draw, fill=black!8, align=center, minimum width=12mm, minimum height=6mm, inner sep=2pt},
  kill/.style={->, dashed},
  data/.style={->, thick}]
\node[box, minimum width=27mm] (prod) at (0,0) {Producer\\(library outbox)};
\node[px] (pb1) at (3.0,0) {proxy};
\node[box, minimum width=20mm] (broker) at (5.5,0) {Broker};
\node[px] (pb2) at (8.0,0) {proxy};
\node[box, minimum width=27mm] (cons) at (11.0,0) {Consumer\\(library inbox)};
\node[px] (pd1) at (0,-1.6) {proxy};
\node[px] (pd2) at (11.0,-1.6) {proxy};
\node[box, minimum width=34mm] (dbp) at (0,-3.2) {Database\\orders ledger $S$, outbox};
\node[box, minimum width=34mm] (dbc) at (11.0,-3.2) {Database\\effect ledger $E$, inbox};
\node[box, minimum width=60mm] (orc) at (5.5,-5.3) {Oracle\\reads only $S$ and $E$};
\draw[densely dotted, rounded corners=4pt] (-2.1,0.8) rectangle (13.1,-4.4);
\node[anchor=south, font=\scriptsize, inner sep=1pt] at (5.5,-4.3) {system under test};
\node[box, minimum width=125mm, minimum height=8mm] (harn) at (5.5,1.9) {Harness: workload, kills at crash points, random kills, broker and database restarts};
\draw[data] (prod) -- (pb1); \draw[data] (pb1) -- (broker); \draw[data] (broker) -- (pb2); \draw[data] (pb2) -- (cons);
\draw[data] (prod) -- (pd1); \draw[data] (pd1) -- (dbp);
\draw[data] (cons) -- (pd2); \draw[data] (pd2) -- (dbc);
\draw[->] (dbp.south) |- (orc.west); \draw[->] (dbc.south) |- (orc.east);
\draw[kill] (harn.south -| prod) -- (prod);
\draw[kill] (harn.south -| broker) -- (broker);
\draw[kill] (harn.south -| cons) -- (cons);
\draw[kill] (pb1) to[bend left=35] node[above, font=\scriptsize] {kill} (prod);
\draw[kill] (pd2) to[bend right=40] node[right, font=\scriptsize] {kill} (cons);
\end{tikzpicture}}
\caption{Measurement setup. Solid arrows carry protocol traffic. In crash-point cells each application reaches its database and its broker through a wire-protocol proxy, which kills the application at a matching message. Dashed arrows are faults injected by the harness or a proxy. The dotted line is the boundary of the system under test. The proxies belong to the harness, although they sit on connections inside the boundary, and they forward the traffic unchanged until a crash point matches. The harness acts on the system from its environment, and the oracle observes it from outside by reading only the two ledgers.}
\label{fig:harness}
\end{figure}
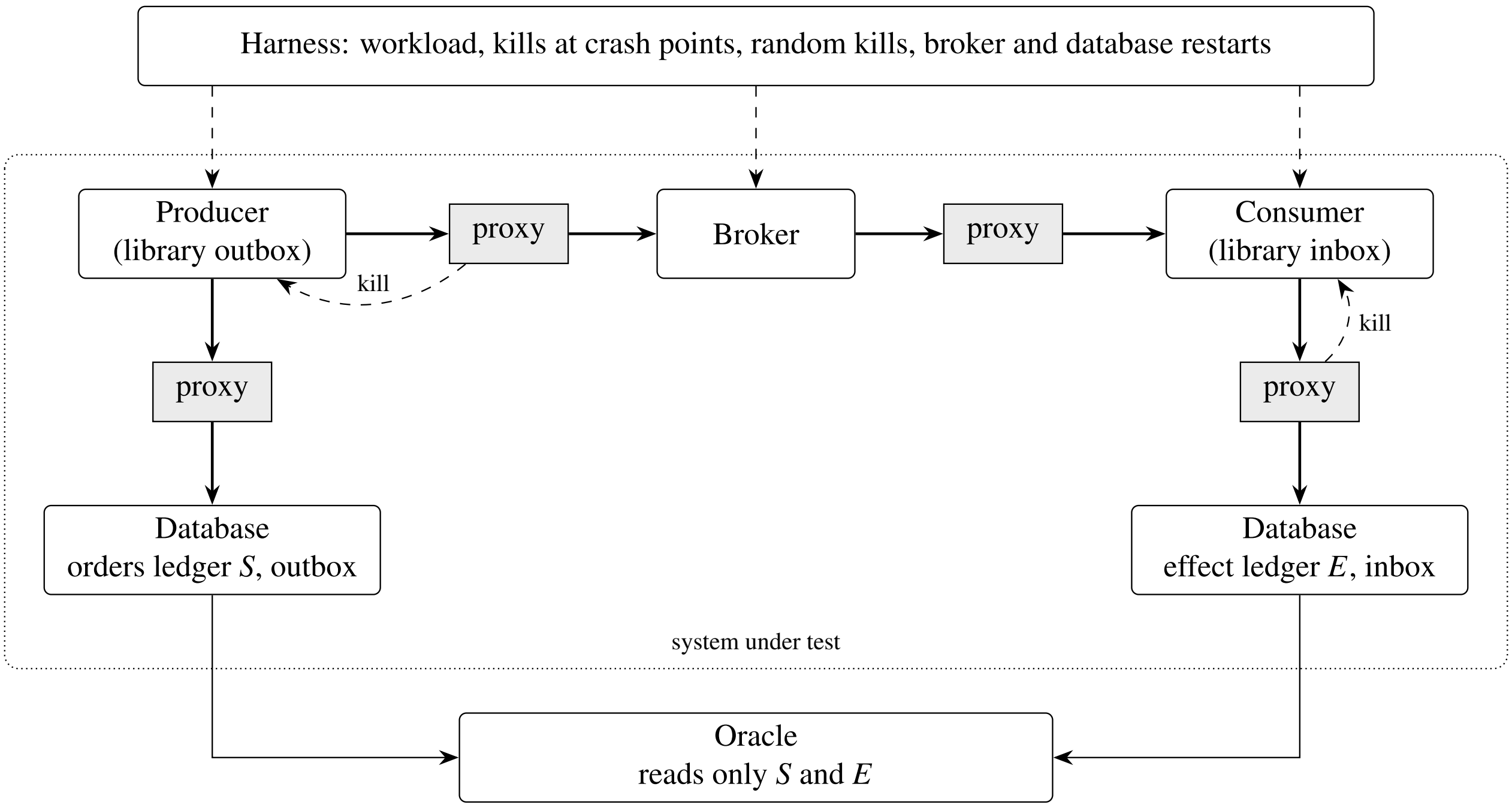

Every run passes through the same phases. The harness starts the broker and the database with empty volumes, so that both ledgers start empty, starts the consumer and then the producer, and injects the faults of the cell while the producer commits its orders. After the end of production it waits in the closing drain until the system is quiescent or the drain timeout is reached (Section~\ref{sec:quiescence}). It then reads the two ledgers, reconciles them (Section~\ref{sec:oracle}) and writes the run record. Figure~\ref{fig:harness} shows the setup of one run, and Section~\ref{sec:boundary} defines the boundary of the system under test.

\subsection{Subjects and Versions}
\label{sec:subjects}

Each subject is a pair of applications built on one library. The underlying libraries and runtimes are open source and document a transactional outbox, an inbox or a change data capture relay. The subjects form a purposive sample, chosen to cover five language platforms, three brokers, two databases and change data capture relays. The six .NET libraries are widely used. On 22 November 2026, NuGet reported 268.0 million total downloads for MassTransit, 91.8 million for NServiceBus, 87.7 million for Rebus, 15.6 million for DotNetCore.CAP, 12.8 million for WolverineFx and 3.8 million for Paramore.Brighter \cite{NuGetStatistics}. We call the last three CAP, Wolverine and Brighter. Total downloads count package restores, so they indicate use and overstate the number of users. The other subjects extend the study to Java, Go, PHP and Node.js, to Kafka and NATS JetStream, and to change data capture relays.

In each subject, the producer commits business orders with sequence numbers and publishes them through the library, and the consumer applies one effect per order in its own database. Table~\ref{tab:subjects} lists the pinned versions. Every .NET project uses a central package-version file and a lock file and is restored in locked mode. Subjects written in Go, PHP, Node.js and Java are built and run in containers pinned by tag and digest. The default backends are RabbitMQ 4.1.4 and PostgreSQL 17.6. The added axes are the Dapr outbox runtime, MassTransit and NServiceBus on SQL Server Express 2025, CAP and Wolverine on Kafka, and Watermill on NATS JetStream. Spring Modulith, Eventuate Tram and Debezium Server form a secondary group with fewer cells, which the protocol calls the second tier.

\begin{table}[!tbp]
\caption{Subjects with pinned library versions. Platform: the language platform of the subject applications. Version sweeps are listed in parentheses.}
\label{tab:subjects}
\footnotesize
\begin{tabularx}{\textwidth}{@{}P{3.3cm}P{1.3cm}P{2.4cm}L@{}}
\toprule
\textbf{Library }& \textbf{Platform} & \textbf{Version} & \textbf{Principal Pinned Components} \\
\midrule
MassTransit & .NET & 8.5.12 (8.4.1, 8.3.7) & MassTransit's RabbitMQ and Entity Framework Core packages at the sweep version; Npgsql provider 10.0.3 in every version \\ \addlinespace[2pt]
Brighter & .NET & 10.8.1 & Paramore.Brighter package family 10.8.1 \\ \addlinespace[2pt]
CAP & .NET & 10.0.2 & DotNetCore.CAP package family 10.0.2; RabbitMQ.Client 7.2.1 \\ \addlinespace[2pt]
Wolverine & .NET & 6.57.0 & WolverineFx package family 6.57.0; RabbitMQ.Client 7.2.2 \\ \addlinespace[2pt]
NServiceBus & .NET & 10.2.9 & Persistence.Sql 9.0.5; NServiceBus.RabbitMQ 11.2.1 \\ \addlinespace[2pt]
Rebus & .NET & 8.9.5 & Rebus.PostgreSql 9.1.1; Rebus.RabbitMq 10.1.2 \\ \addlinespace[2pt]
Dapr & Go & 1.19.0 & daprd image by digest; default and hardened component profiles \\ \addlinespace[2pt]
Watermill & Go & 1.5.3 & watermill-nats 2.2.0; NATS server 2.15.1 \\ \addlinespace[2pt]
Spring Modulith & Java & 2.1.2 & Spring AMQP 4.1.2; subject in a pinned container \\ \addlinespace[2pt]
Eventuate Tram & Java & 0.39.0 & CDC reader 0.20.0; Kafka 4.4.0 \\ \addlinespace[2pt]
Debezium Server & Java & 3.7.0 & Kafka 4.4.0; PostgreSQL with wal2json \\ \addlinespace[2pt]
Ecotone & PHP & 1.328.3 & Subject in a pinned container \\ \addlinespace[2pt]
pg-transactional-outbox & Node.js & 0.6.7 & Subject in a pinned container \\
\bottomrule
\end{tabularx}
\end{table}

\subsection{Configurations and Controls}

Each subject has up to four kinds of arm (Table~\ref{tab:configs}). The default arm uses the library's defaults with its documented outbox and inbox enabled. The safe arm uses a setting that the documentation recommends for the property, or a stated design choice where the documentation recommends none. Its name records the intent of the arm and implies no verified safety. Diagnostic arms vary one setting, such as the isolation level or a batch size, to explain a result, and they test no hypothesis.

Controls produce violations on purpose. They play the role that seeded faults play in the verification of system models, where each seeded fault must produce its expected violation \cite{Dunbar2024,Tao2026}. The outbox-off control publishes without an outbox row in the business transaction and must lose messages; the inbox-off control consumes without an inbox record and must duplicate effects.

Every subject except Dapr has a loss control at its producer publish, send or write step, and every such subject with an inbox arm has a duplicate control at the acknowledgment or effect step. CAP has no inbox arm, and for Rebus the acknowledgment cell is the duplicate control. Dapr has no crash points, and its controls use random, broker, database and sidecar kills. A control that fails to produce its violation invalidates its family. In protocols 1 to 5 and 7, the consumer applications keep each library's default error handling and configure no retry policy.

\begin{table}[!tbp]

\caption{Configurations of the subjects. The first six rows list the .NET subjects, and the last five rows the other seven, which have a default arm and controls and no safe arm.}
\label{tab:configs}

\footnotesize
\begin{tabularx}{\linewidth}{@{}P{3.0cm}LLL@{}}
\toprule
\textbf{Subject }& \textbf{Default Arm} & \textbf{Safe Arm} & \textbf{Basis} \\
\midrule
MassTransit & Outbox and consumer inbox on; isolation level not set (RepeatableRead in 8.5.12) & Serializable for the outbox and the inbox; nothing else & Design choice for 8.5.12 (see the corrections below) \\ \addlinespace[2pt]
Brighter & Outbox on; \texttt{OnceOnly} true, and false in one acknowledgment-point cell & None & Documentation states the default, false (see the corrections below) \\ \addlinespace[2pt]
CAP & Outbox on; publisher confirms off & Publisher confirms on & Design choice; confirms are the documented broker option \\ \addlinespace[2pt]
Wolverine & Durable outbox and inbox; confirmations and tracking off & Broker cells: confirmations and tracking on. Publish-point cell: confirmations only (diagnostic) & The 6.57.0 guide asks for both \\ \addlinespace[2pt]
NServiceBus & SQL outbox and inbox; ReadCommitted & Serializable & Design choice \\ \addlinespace[2pt]
Rebus & Outbox on; no consumer deduplication & None & Safe pattern needs user code \\
\midrule
Dapr & Outbox on; inbox written by the subject; hardened or default component profile & None & Diagnostic profiles; hardened: durable queue, manual acknowledgment, persistent delivery, publisher confirms \\ \addlinespace[2pt]
Watermill & Outbox with forwarder and inbox on & None & Library defaults \\ \addlinespace[2pt]
Spring Modulith & Publication registry on; inbox written by the subject & None & Library defaults; publisher-confirm type unset \\ \addlinespace[2pt]
Eventuate Tram, Debezium & Outbox read by the CDC relay; inbox of the library or of the subject & None & Library defaults \\ \addlinespace[2pt]
Ecotone, pg-transactional-outbox & Outbox and inbox on; publisher confirms on & None & Set by the subject \\
\bottomrule
\end{tabularx}

\end{table}

\subsubsection*{Corrections to Protocol 1}\label{sec:mtcorr}
The protocol 1 document describes the MassTransit safe arm as documented Serializable isolation, a description that rests on version 9 documentation. Version 8.5.12 defaults to RepeatableRead, and no documentation for that version was found. The arm consists of exactly one change, Serializable isolation for the producer's outbox and the consumer's inbox, and for 8.5.12 it is a design choice. The protocol 1 document also lists \texttt{OnceOnly} false, the library default, as the setting of Brighter's default arm. The harness passes \texttt{OnceOnly} true to Brighter's consumer unless a cell names a value, and only the acknowledgment-point cell that tests the default names one. All other Brighter cells, the loss cells of Section~\ref{sec:res-overview} among them, therefore ran with \texttt{OnceOnly} true. The setting belongs to the consumer's inbox, which with \texttt{OnceOnly} true rejects a message whose record exists, and the record is written after the handler has committed the effect. The frozen protocol file stays unchanged.

\subsection{Fault Families, Crash Points and the Fault Model}
\label{sec:faultmodel}

The fault model consists of crash and restart faults and of one timing fault, the expired deduplication window. Byzantine behavior and security breaches, such as forged, altered or deliberately replayed messages or a compromised broker, are outside it, and Table~\ref{tab:families} therefore lists no such family. The study tests no authentication or integrity mechanism.

Table~\ref{tab:families} lists the fault families. Random kills apply to the six .NET libraries, Dapr and Watermill, and deterministic crash points to the wire-protocol steps that a proxy can parse. Broker and database restarts apply to dedicated cells; deduplication-window expiry applies to MassTransit, NServiceBus and Wolverine; relay kills apply to the change data capture relays. Application processes on the host are killed with \texttt{Popen.kill()} (SIGKILL), and containerized processes with \texttt{docker kill -{}-signal KILL}.

\begin{table}[!tbp]

\caption{Fault families. Orders: business transactions per run. Every family is a crash and restart fault except the window expiry, which is a timing fault. Security breaches are outside the fault model and have no family.}
\label{tab:families}

\footnotesize
\begin{tabularx}{\linewidth}{@{}P{3.4cm}LL@{}}
\toprule
\textbf{Family} & \textbf{Mechanism} & \textbf{Parameters} \\
\midrule
Random kill & The application process is killed at random times & Interval 1--4 s; restart after 0.2--1.0 s; 4000 orders; at least 10 kills \\ \addlinespace[2pt]
Crash point & A wire-protocol proxy kills the application at a matching protocol message, which it does not forward & Scheduled fires at predefined matches; 10 fires (3 or 1 in four cells); 1000 orders (3000 in two Debezium cells) \\ \addlinespace[2pt]
Post-forward crash point & As above, but the matching message is forwarded before the kill & As above \\ \addlinespace[2pt]
Broker kill & The broker container receives SIGKILL and restarts & At least three per run; 1200 orders (1000 in three cells) \\ \addlinespace[2pt]
Database kill & The database container receives SIGKILL and restarts & At least three per run; 1200 orders \\ \addlinespace[2pt]
Window expiry & The matched acknowledgment is withheld for 90 s while the consumer stays alive; the consumer is then killed & Window 10 s \\ \addlinespace[2pt]
Relay kill & The change data capture relay container receives SIGKILL and restarts & At least three per run during production; 1000 orders at 115 ms intervals \\
\bottomrule
\end{tabularx}

\end{table}

The crash-point proxies are TCP proxies placed between each application and its database or broker. A proxy splits the bytes that the application sends into the messages of the wire protocol and forwards them unchanged until one of them matches a crash point. The PostgreSQL proxy matches the SQL text of simple-query and parse messages against a regular expression, and for the subjects that run in containers it instead matches the bind message of a prepared statement whose text matched. The AMQP proxy matches method frames by class and method identifier, \texttt{basic.publish} for the publish point and \texttt{basic.ack} for the acknowledgment point. The Kafka proxy matches request frames by API key, produce for the send point and offset-commit for the acknowledgment point.

Each crash point has a predefined match rule (Table~\ref{tab:points}) and a schedule of three numbers: the first match at which it fires, the number of matches between two fires and the limit on the number of fires. Matches are counted across connections and restarts of the application, so a crash point samples a bounded number of the matches in a run. When a crash point fires, the proxy searches the matched message and, for an AMQP publish, the content frames that follow it for the sequence number of the order and for the message identifier, and the kill record carries what it finds. Attribution rests on this record (Section~\ref{sec:quiescence}). Because the proxies parse only PostgreSQL, AMQP and Kafka traffic, the crash points of Watermill are database steps, and container and random kills exercise its JetStream side.

At a match, the proxy forwards the messages that arrived before the matched frame, withholds that frame and kills the application, so the frame never reaches the broker or the database. This pre-forward variant therefore models a message lost in transit and a host that fails before the frame arrives. A plain process exit after the write has reached the operating system normally delivers the write, and the post-forward variant models that case by forwarding the frame, and for an AMQP publish its content frames, before the kill. A loss under both variants is a library-level loss. A loss under the pre-forward variant alone is a transit-loss result: it needs the frame to be lost before the broker receives it. A loss under the post-forward variant alone would point to a harness defect, and the harness is inspected for one before any result is reported.

\begin{table}[!tbp]
\caption{Crash points by subject, named by the wire-protocol step at which the proxy fires. The upper part lists the six .NET subjects on RabbitMQ and PostgreSQL. The lower part lists the crash points that protocol 1 uses for the other backends and subjects.}
\label{tab:points}

\footnotesize
\begin{tabularx}{\linewidth}{@{}P{5.2cm}L@{}}
\toprule
\textbf{Subject} & \textbf{Crash Points }\\
\midrule
MassTransit & producer-publish (AMQP publish); producer-outbox-delete; consumer-ack; consumer-effect-insert \\
Brighter & producer-publish; producer-outbox-mark (dispatched flag); consumer-ack; consumer-effect-insert; consumer-inbox-insert \\
CAP & producer-publish; producer-outbox-write; producer-outbox-mark; consumer-ack; consumer-effect-insert; consumer-inbox-insert \\
Wolverine & producer-publish; producer-outbox-delete; consumer-ack; consumer-effect-insert; consumer-inbox-insert; consumer-inbox-handled \\
NServiceBus & producer-publish; producer-outbox-mark; consumer-ack; consumer-effect-insert; consumer-inbox-insert \\
Rebus & producer-publish; consumer-ack; consumer-effect-insert \\
\midrule
CAP, Wolverine (Kafka) & as above, with producer-send (Kafka produce request) for producer-publish and consumer-ack at the offset-commit request \\
MassTransit, NServiceBus (SQL Server) & producer-publish; consumer-ack \\
Spring Modulith, Ecotone, pg-transactional-outbox & producer-publish (loss control only); consumer-ack \\
Eventuate Tram, Debezium & producer-send (Kafka produce request; loss control only); consumer-ack (offset-commit request) \\
Watermill & producer-order-commit (loss control only); producer-outbox-mark; consumer-effect-insert; consumer-inbox-insert \\
Dapr & none \\
\bottomrule
\end{tabularx}

\end{table}

\subsection{Cells and Runs}
\label{sec:cells}

A cell fixes a subject, an arm, a fault family, a crash point where applicable and an order count. A cell in which no fault is injected is called fault-free. The protocol 1 cell file has 186 cells: 99 for the six .NET subjects on RabbitMQ and PostgreSQL, 67 for the added axes, 12 for the secondary group, and 8 for Ecotone and pg-transactional-outbox. Of these, 185 are scheduled, and the remaining cell is an unscheduled probe of CAP's retention. Each scheduled cell has five runs with seeds 1 to 5, which gives 925 scheduled runs, 845 on the arm64 host and 80 on the x86-64 host. The family rule (Section~\ref{sec:versions}) stopped 64 Dapr runs, which leaves 861 runs in scope. Cell identifiers and seeds were recorded before the first official run.

A seed fixes the random choices of a run: the times and targets of random kills, the intervals between broker, database and relay kills, and the restart delays. In crash-point cells the kills fire at predefined matches, so the five runs of such a cell differ in their restart delays and in the timing of the system itself.

One cell serves as an example. The cell that kills CAP's producer at the publish point with publisher confirms on has 1000 orders per run, a schedule of ten fires and five runs. In each run the proxy kills the producer ten times at a \texttt{basic.publish} frame that it does not forward, the harness restarts the producer after each kill, and after the drain the oracle counts the orders without an effect row, which were 9, 9, 8, 10 and 9 in the five runs. The outcome of the cell is therefore a loss in five of five runs and 45 of 50 kills followed by a loss, and Section~\ref{sec:res-cap} relates it to the documentation and to the code of the library.

\subsection{Protocol Versions and Scope}
\label{sec:versions}

Section~\ref{sec:design} defined a protocol and its freeze, and this section states what each protocol adds and why. Protocol 1 is frozen, and its family rule stops the remaining cells of a family whose control verdict is failed or undecided. Protocol 2 has its own cell file, record and freeze, and its results are reported apart from protocol 1. It reruns, with five seeds each, four cells that defects in the protocol 1 harness design left without a verdict (Section~\ref{sec:res-censored}). These are the Wolverine inbox-insertion cells over RabbitMQ and over Kafka, the Wolverine outbox-deletion cell over Kafka and the Debezium acknowledgment cell. Its schedules are sized from observed match counts, a reading option treats a consumer group without members or commits as empty, and every verdict rule stays as in protocol 1. Protocol 2 leaves Dapr out, because Dapr's duplicate control stayed short of quiescence and stopped the family. Dapr is therefore reported descriptively.

Protocols 3 to 7 are exploratory annexes, each with its own cell file, record and freeze. Each derives its cells from protocol 1 cells by changing named fields, states its predictions before its official runs, and runs five seeds per cell. Protocols 3 to 6 run on the arm64 host, and Section~\ref{sec:res-protocol3} lists their cells. Protocol 6 tests the external validity of protocol 1 with quorum queues for CAP and Brighter and with the consumer retry policy that MassTransit documents for transient errors, ten retries 200~ms apart. Protocol 7 repeats seven of the eight cells whose losses protocols 1, 4 and 5 attribute to dead-lettering by count. The eighth, the fault-free Serializable cell of protocol 5, was left out, so its subclass still rests on counts. At the end of each run, the harness reads every message of the error queue or dead-letter table and leaves the queue or table unchanged. It maps the order identifier in each message body to the producer's ledger, so that each missing order can be matched to the dead letters of its run.

Table~\ref{tab:freeze} dates each freeze and the official runs that followed it. Each pre-registration in the artifact records the code commit of its freeze, and the SHA-256 of each cell file lets a reader check that the file is the one that the runs used.

\subsection{Oracle}
\label{sec:oracle}

The oracle reads two ledgers. The source ledger $S$ is the set of committed orders, each with a unique identifier and a sequence number. The effect ledger $E$ is the multiset of effect rows $(o,m,r)$ written by the consumer's business transaction, where $o$ is the order, $m$ the message identifier and $r$ a redelivery indicator. For an order $o$, $E_o$ denotes its rows. Reconciliation reads only $S$ and $E$. Each run yields three sets.
\begin{itemize}
\item Loss, $L=\{\,o\in S : E_o=\emptyset\,\}$, reported only when the run is quiescent.
\item Phantom effects, $P=\{\,(o,m,r)\in E : o\notin S\,\}$.
\item Duplicated orders, $D=\{\,o : |E_o|\ge 2\,\}$. The number of duplicate effects of a run is $\sum_{o\in D}(|E_o|-1)$, the rows beyond the first of each order.
\end{itemize}

A loss verdict requires quiescence, and a run with a harness error is excluded from every rate. Phantoms and duplicates are recorded in every run without a harness error, and a control verdict also requires quiescence. Following the decomposition of exactly-once into at-least-once delivery and the absence of unsafe behavior \cite{Andreakis2026}, we define for a quiescent run $\mathit{alo}\equiv(L=\emptyset)$ and $\mathit{unsafe}\equiv(P\neq\emptyset\vee D\neq\emptyset)$. The run is exactly-once when $\mathit{alo}\wedge\neg\mathit{unsafe}$ holds.

\begin{table}[!tbp]
\caption{The seven protocols: what each tests, its freeze and its official runs, in 2026, times in UTC. Cells: cells in the cell file. Frozen: the time of the freeze commit. Official runs: the start of the first official run and the last day of the runs, as the run records carry them; protocol 7 was frozen at 19:53:25 and its first official run started at 19:53:58. SHA-256: the first twelve hexadecimal digits of the cell file's hash. Source: the pre-registration files, the cell files and the run records of the artifact~\cite{Har2026}.}

\label{tab:freeze}
\footnotesize
\begin{tabularx}{\linewidth}{@{}ccLP{1.9cm}P{2.8cm}P{2.75cm}@{}}
\toprule
\textbf{Protocol} & \textbf{Cells} & \textbf{What It Tests} & \textbf{Frozen} & \textbf{Official Runs} & \textbf{Cell File SHA-256} \\
\midrule
1 & 186 & Pre-registered and confirmatory: the hypotheses (Section~\ref{sec:hypotheses}) and the verdicts of the thirteen subjects & 5 November 22:00 & 5 November 22:04 to 8 November & \texttt{837b249882ee}\ldots \\ \addlinespace[2pt]
2 & 4 & Annex: four cells that protocol 1 left without a verdict, with corrected schedules & 8 November 20:16 & 8 November 21:07 & \texttt{3097da36bc32}\ldots \\ \addlinespace[2pt]
3 & 3 & Exploratory: Wolverine with confirmations and tracking; its outbox-delete point with the inbox off; MassTransit's drain with ReadCommitted & 9 November 07:06 & 9 November 07:50 & \texttt{5c8d346e1572}\ldots \\ \addlinespace[2pt]
4 & 5 & Exploratory: Brighter with persistent delivery; dead letters of Wolverine on Kafka; abandoned inbox rows of pg-transactional-outbox; order of effects & 9 November 19:09 & 9 November 19:41 & \texttt{54ab6050bd44}\ldots \\ \addlinespace[2pt]
5 & 6 & Exploratory: cells left censored or undecided by protocols 1 and 2; Brighter under a graceful broker stop; CAP with broker counters & 10 November 09:38 & 10 November 09:40 & \texttt{41ca364ebe1c}\ldots \\ \addlinespace[2pt]
6 & 3 & Exploratory: external validity of protocol 1 with quorum queues and with a documented retry policy & 13 November 22:44 & 13 November 22:53 to 14 November & \texttt{1e78dd284bcc}\ldots \\ \addlinespace[2pt]
7 & 7 & Exploratory: lost orders matched to the dead letters of their run, order by order, in seven cells & 20 November 19:53 & 20 November 19:53 to 21 November & \texttt{b669e15a3bdc}\ldots \\
\bottomrule
\end{tabularx}

\end{table}

Only orders are elements of $S$; messages do not appear in it. Each effect row names the order that its message carried. The identifier $m$ is set on the producer side, by the library or by the subject application, and it travels with the message. The broker assigns neither $o$ nor $m$. The indicator $r$ is recorded by the consumer, and its source differs between subjects, for example the broker's redelivery flag, a delivery count or retry header of the library, or a lookup of an earlier effect row with the same $m$. It serves as a diagnostic only. The verdicts use only $o$: they count the rows of each order, so a second row counts as a duplicate effect whether or not it carries the same $m$. For example, if order 17 is applied twice, $E$ holds two rows that name it, so $17\in D$ with one duplicate effect; if no row names order 17 at quiescence, $17\in L$.

\subsubsection*{Soundness of the Verdicts}

Three properties hold under stated assumptions. (A1) The ledgers are the tables that the business transactions of the producer and the consumer write, and nothing else writes them, so a row exists exactly when its transaction has committed. (A2) Order identifiers are unique. (A3) Effect rows are only inserted. (A4) At quiescence the library and the broker hold no pending work that could produce an effect without an operator's action. Under A1 and A2, a phantom requires an effect row for an order that was never committed, so $P\neq\emptyset$ implies a defect. Under A3, $|E_o|\ge2$ persists, so a duplicate is a permanent outcome whether or not the run is quiescent. Under A3 and A4, an order that lacks an effect at quiescence keeps lacking it unless an operator intervenes. A loss is therefore a business effect that is still missing when the library's automatic processing and retries have ended. Whether an operator can still recover the order is a second property, reported as the loss subclass (Section~\ref{sec:reporting}). A message in an error queue is recoverable in this sense and lies outside the pending work of A4, because no component delivers it again on its own. The quiescence rule below makes A4 checkable by reading the persisted work of the library and the queues of the broker.

\subsection{Quiescence and Attribution}
\label{sec:quiescence}

Quiescence is checked in the closing drain, and a run is quiescent when all of the following hold:
\begin{itemize}
\item The producer's pending outbox work is zero, including rows owned by a dead process.
\item The consumer's pending work is zero where the library keeps such work.
\item Every queue that the harness watches for the subject is empty and holds zero unacknowledged messages.
\item The effect count stays constant for ten seconds.
\item The number of consumers is at most the baseline.
\end{itemize}

For NServiceBus and Rebus the watched queues include the error queues, and for the other libraries they leave them out. Including an error queue is stricter than A4, because a run with a dead-lettered message then stays short of quiescence. This stricter check left two Rebus runs undecided until protocol 5 removed the error queue from it (Section~\ref{sec:res-censored}). For the added axes and the secondary group, the drain also reads the library's own pending state: Dapr's outbox rows, the JetStream stream and consumer state, Kafka offsets and lag, and the incomplete publications of Spring Modulith. Reading library state at this point is deliberate, because a run can look settled while a dead process owns pending work. The verdicts themselves are computed from the ledgers alone.

The drain time of a run is measured from the end of production, after which no fault is injected, to the moment at which the conditions above have held for ten seconds. The drain time includes these ten seconds. The drain timeout is 2400 s. Three groups of cells have 3000 s: the fault-free MassTransit cells, the random-kill cells of the six .NET subjects on RabbitMQ and the fault-free cells of the added axes. The two Watermill cells that vary the acknowledgment wait have 600 s. A drain that reaches the timeout is censored. Timing-sensitive cells count only runs that had the host to themselves.

A violation is attributed to a kill when the kill event records the sequence number or message identifier of the affected order. Attribution rules were recorded before the official runs. Unattributed violations are reported separately and stay out of per-kill rates.

\subsection{Classification Against the Documentation}
\label{sec:classification}

Each documented guarantee is recorded in a claim catalog with the quoted sentence, the URL, the version label, the property it implies and the cells that test it. Each violation type in each configuration is then classified against the documentation page read for that library and configuration. \emph{Held} means that no violation occurred and the documentation states the guarantee. \emph{D} means that the documentation describes the behavior as possible. \emph{Contradiction} means that the documentation states an explicit guarantee, such as ``never'' or ``guaranteed'', that the behavior contradicts, and this verdict requires a quotation checked against the page text. \emph{U} means that the documentation read has no statement for the behavior. A claim on which no official run bears, such as one supported by a source reading alone, is recorded as not tested. Where the page states no version, or a version other than the pinned package, the verdict is marked in the table of verdicts per library (Section~\ref{sec:discussion}). \emph{Undecided} covers a run without quiescence, a harness error and a failed attribution.

The verdicts differ in strength: one observed counterexample contradicts an explicit guarantee, whereas Held reports that the tested cells and schedules produced no counterexample.

\subsection{Loss Subclasses and Reporting Tiers}
\label{sec:reporting}

The reporting layer leaves the oracle verdict unchanged and adds a description of each missing order from the library's own stores.
\begin{description}
\item[Silent loss] No trace in any library store. For libraries that delete outbox rows on success, the count is an upper bound.
\item[Dead-lettered loss] The message is in an error queue or a failed-state table, from which an operator can recover it. The count comes from queue depth or table size and is an upper bound. Protocol 7 matches the losses of seven cells to the dead letters by order.
\item[Marked-succeeded loss] The library records the publication as successful and no delivery reached the consumer. The count is a lower bound.
\end{description}

Each finding is placed in one of four tiers.
\begin{description}
\item[Tier 1] A violation under the setting that the documentation provides for the guarantee, reported only after its mechanism has been verified in the code and in the crash-point variants.
\item[Tier 2] A violation under the default arm that contradicts an explicit guarantee in the documentation read for the library (Contradiction).
\item[Tier 3] A violation that the documentation describes as possible (D), under the default arm or an arm that leaves a documented requirement unmet.
\item[Tier 4] A loss that the library moves to an error or failed state, or a violation that depends on the library's error handling rather than on its delivery guarantee.
\end{description}

A violation with a U or undecided verdict carries no tier.

\subsection{Hypotheses}\label{sec:hypotheses}

The hypotheses were stated in protocol 1.
\begin{itemize}
\item Producer: at the publish point, the per-kill loss probability is lower with the outbox on than in the outbox-off control.
\item Broker: for the two libraries whose publisher confirms default to off, broker-kill loss is higher with confirms off than on.
\item Consumer: at the acknowledgment point, duplicate effects are rarer with the inbox on than off, for libraries whose inbox is documented to prevent them.
\item Inbox insertion: for Brighter, whose inbox is documented as not transactional, a kill at inbox insertion produces duplicates.
\item Producer duplicates: a kill between publish and outbox-row removal produces no duplicates with the inbox on and produces them with the inbox off.
\item Liveness: drain times differ between MassTransit versions and isolation levels under load, and consumer kills lengthen the drain.
\item Deduplication window: redelivery after expiry produces duplicates, and redelivery inside the window does not.
\item Secondary group: Spring Modulith loses messages under broker failure, and Eventuate and Debezium relay kills produce duplicates.
\end{itemize}

The producer and consumer hypotheses compare a library with its own control. They test whether the outbox and the inbox remove the violation that the control seeds. The exploratory comparisons are descriptive. They cover CAP and Wolverine on RabbitMQ and on Kafka, MassTransit and NServiceBus on PostgreSQL and on SQL Server, the order in which effects are applied in fault-free runs, and Dapr's two component profiles.

\subsection{Outcomes and Statistics}
\label{sec:stats}

The results report each cell first at the level of runs, as the number of runs with a violation of each type and the count of affected effects in each run. The pre-registered primary outcome is the per-kill violation probability of each violation type in each cell, computed as the number of kills followed by at least one attributed violation of that type, divided by the number of kills. A kill counts once however many effects it leaves missing or duplicated, so this rate differs from a count of effects per kill. A crash-point cell has five runs with ten kills each, 50 kills in total, except the four cells with a lower crash limit. For broker and database kills, for which a per-kill rate is undefined, the run-level indicator is reported over five runs. All intervals are exact two-sided Clopper--Pearson 95\% intervals. Over five runs, 0 of 5 gives $[0.000, 0.522]$, 1 of 5 $[0.005, 0.716]$, 3 of 5 $[0.147, 0.947]$ and 5 of 5 $[0.478, 1.000]$. Over 50 kills, 0 gives an upper limit of 0.071 and 50 a lower limit of 0.929. These limits state what five runs and 50 kills can show. A cell that stays free of violations in 50 kills bounds the per-kill rate at 0.071, so the design shows violations at rates of several percent and above and does not estimate smaller rates, as the protocol states.

The arms of a subject within one protocol share the host, the workload and the seeds; comparisons across protocols are unpaired, and the results mark them as such. Drain times are compared by the ratio of their medians and by Cliff's $\delta$ over all pairs of runs. With five runs per cell, $\delta=1$ states that every run of one cell exceeds every run of the other.

\subsection{Stopping, Exclusion and Reruns}

A cell stops for inspection when two of its last five attempts have ended in a harness error. After two consecutive drain timeouts, the remaining runs of the cell are skipped and the cell is censored. A crash-point run that fires fewer times than its cell's frozen crash limit is invalid, and its cell stops until the schedule has been checked. The limit is ten in every crash-point cell except four: two Watermill outbox-mark cells and a diagnostic Kafka acknowledgment cell have three, and the Kafka duplicate control has one. After a harness error or an infrastructure fault, the failed attempt is kept unchanged under its own name and the run is repeated. Reruns are never made to change an outcome.

The protocol also set an extension rule, under which a cell with one to five violations of a type in 50 kills is extended once by five runs. Counted by the kills to which a violation was attributed, two cells with duplicate effects qualified, CAP's post-forward cell at the publish point and Rebus's publish-point cell. Counted by violations, two further cells fall in this range, Rebus's effect-step cell with two unattributed duplicate effects and the acknowledgment-point cell of pg-transactional-outbox with one unattributed loss. The extension was not run, a deviation from the protocol, and no verdict depends on the narrower interval that it would have given.

\subsection{Gates}
\label{sec:gates}

A subject entered official cells only when its gates had closed: a smoke run, passing controls, calibrated schedules, and validated switches for every non-default setting. Two decisions taken before the freeze affect the reading of the results. The Spring Modulith broker cell restarts its producer once before the drain, so that the library resubmits incomplete publications, and this step lets the cell settle. The NATS JetStream cells inside and outside the deduplication window were dropped for lack of an acknowledgment kill point, which would need a proxy that parses the NATS protocol.

\subsection{Reproducibility Setup}
\label{sec:repro}

An x86-64 Linux cloud host runs the 16 SQL Server cells, because the SQL Server image exists only for x86-64. An Oracle Cloud Ampere A1 virtual machine with two Oracle CPUs (OCPUs), 12 GB memory and Ubuntu 24.04 on aarch64 runs the other 169 cells, and each subject runs on one host. Protocol 7 ran in two containers of an x86-64 Linux cloud host, each with 4 CPUs and 15.7~GiB memory and its own Docker daemon. The band of the .NET software development kit (SDK) is pinned in \texttt{global.json} (SDK 10.0.100, roll-forward \texttt{latestFeature}). Images are referenced by tag and digest, and a registry mirror may be used if it serves the same digests. The harness uses only the standard library of Python (version 3.12.3 on the arm64 host, and versions 3.13.17 and 3.13.18 on the x86-64 hosts), Docker (versions 29.9.2, 29.9.3 and 29.10.0) with Compose v2 and the .NET SDK (version 10.0.301, and version 10.0.403 for protocol 7).

Each run record stores the SDK and runtime versions, the resolved packages, the image references and identifiers, and host information. The released artifact contains the harness, the subject applications, the lock files, the protocol, the claim catalog, the checks, the run records and the scripts that regenerate the tables and figures built from the records, including the liveness statistics. Two figures, in Sections~\ref{sec:discussion} and~\ref{sec:threats}, plot values of the tables in this paper.

\section{Results}
\label{sec:results}

This section reports protocol 1 on both hosts. The SQL Server cells ran on the x86-64 host and all other cells on the arm64 host (Section~\ref{sec:repro}). Protocol 2 and the exploratory protocols 3 to 7 are reported in their own subsections (Sections~\ref{sec:res-v2} and~\ref{sec:res-protocol3}). Counts are per run unless a per-kill rate is stated, and intervals are as in Section~\ref{sec:stats}.

\subsection{Controls and Fault-Free Runs}
\label{sec:res-oracle}

Every control with valid runs produced its seeded violation, a loss or a duplicate, in every valid run. This amounts to 155 of 155 control runs over 31 controls in 17 subject configurations (pooled interval $[0.976, 1.000]$). Dapr's loss control under random kills is among the 31. Dapr's other five controls lack a valid run, because one of them stayed short of quiescence and stopped the Dapr family under the frozen stopping rule (Section~\ref{sec:res-censored}).

The fault-free cells show whether a configuration violates the guarantee on its own. Their 85 valid runs were free of loss and of phantom and duplicate effects. Six further runs show that a fault-free run can still violate the guarantee. These runs were still draining at the timeout, two in each of three cells (Section~\ref{sec:res-censored}). The two Watermill runs with the inbox off, for example, recorded 19 duplicate effects each, because the handler outlasts the acknowledgment wait and JetStream redelivers the message. Effect rows are only inserted, so these duplicates stand although the drain was incomplete. The two MassTransit runs with the Serializable isolation level still had effects missing at the timeout, and protocol 5 confirmed that this cell loses messages without any injected fault (Section~\ref{sec:res-protocol5}).

In every run that the oracle reconciled, each observed effect corresponded to a committed order, so the records hold no phantom effect.

\subsection{Overview}
\label{sec:res-overview}

The 821 valid runs of protocol 1 contain 7775 application kills, 3806 of a producer and 3969 of a consumer, and 1090 kills of a broker, a database or a relay. Table~\ref{tab:lossy} lists every non-control cell with a loss verdict, with its tier and loss subclass as defined in Section~\ref{sec:reporting}. The losses differ in kind. The strongest finding is a CAP setting whose effect differs from what its name says. Most broker-kill losses follow from defaults that the libraries document or let the user change, and the MassTransit losses follow from its error handling, which moves failing messages to an error queue. Figure~\ref{fig:matrix} summarizes the verdicts by subject and fault family.

\begin{figure}[!tbp]
\centering
\resizebox{\textwidth}{!}{\begin{tikzpicture}[x=1cm,y=1cm]
  \node[anchor=south west] at (0.05,0) {\small subject};
  \node[anchor=south, align=center, text width=1.3cm] at (5.850,0) {\footnotesize crash\\points};
  \node[anchor=south, align=center, text width=1.3cm] at (7.150,0) {\footnotesize random};
  \node[anchor=south, align=center, text width=1.3cm] at (8.450,0) {\footnotesize broker};
  \node[anchor=south, align=center, text width=1.3cm] at (9.750,0) {\footnotesize database};
  \node[anchor=south, align=center, text width=1.3cm] at (11.050,0) {\footnotesize relay};
  \node[anchor=south, align=center, text width=1.3cm] at (12.350,0) {\footnotesize window\\expiry};
  \node[anchor=south, align=center, text width=1.3cm] at (13.650,0) {\footnotesize none};
  \draw[black!60] (0,-0.2) -- (14.3,-0.2);
  \node[anchor=west] at (0.05,-0.500) {\small MassTransit (.NET)};
  \fill[black] (5.540,-0.610) rectangle (5.760,-0.390);
  \draw[black, line width=0.6pt] (6.050,-0.500) circle (0.12);
  \draw[black, line width=0.6pt] (7.150,-0.500) circle (0.12);
  \fill[black] (8.450,-0.500) circle (0.04);
  \fill[black] (9.640,-0.610) rectangle (9.860,-0.390);
  \draw[black, line width=0.6pt] (12.350,-0.500) circle (0.12);
  \fill[black] (13.650,-0.500) circle (0.04);
  \node[anchor=west] at (0.05,-1.000) {\small Brighter (.NET)};
  \draw[black, line width=0.6pt] (5.850,-1.000) circle (0.12);
  \draw[black, line width=0.6pt] (7.150,-1.000) circle (0.12);
  \fill[black] (8.340,-1.110) rectangle (8.560,-0.890);
  \fill[black] (9.640,-1.110) rectangle (9.860,-0.890);
  \fill[black] (13.650,-1.000) circle (0.04);
  \node[anchor=west] at (0.05,-1.500) {\small CAP (.NET)};
  \fill[black] (5.540,-1.610) rectangle (5.760,-1.390);
  \draw[black, line width=0.6pt] (6.050,-1.500) circle (0.12);
  \draw[black, line width=0.6pt] (7.150,-1.500) circle (0.12);
  \fill[black] (8.140,-1.610) rectangle (8.360,-1.390);
  \draw[black, line width=0.6pt] (8.650,-1.500) circle (0.12);
  \draw[black, line width=0.6pt] (9.750,-1.500) circle (0.12);
  \fill[black] (13.650,-1.500) circle (0.04);
  \node[anchor=west] at (0.05,-2.000) {\small Wolverine (.NET)};
  \fill[black] (5.740,-2.110) rectangle (5.960,-1.890);
  \fill[black] (7.040,-2.110) rectangle (7.260,-1.890);
  \fill[black] (8.340,-2.110) rectangle (8.560,-1.890);
  \fill[black] (9.640,-2.110) rectangle (9.860,-1.890);
  \draw[black, line width=0.6pt] (12.350,-2.000) circle (0.12);
  \fill[black] (13.650,-2.000) circle (0.04);
  \node[anchor=west] at (0.05,-2.500) {\small NServiceBus (.NET)};
  \fill[black] (5.850,-2.500) circle (0.04);
  \fill[black] (7.150,-2.500) circle (0.04);
  \fill[black] (8.450,-2.500) circle (0.04);
  \fill[black] (9.750,-2.500) circle (0.04);
  \draw[black, line width=0.6pt] (12.350,-2.500) circle (0.12);
  \fill[black] (13.650,-2.500) circle (0.04);
  \node[anchor=west] at (0.05,-3.000) {\small Rebus (.NET)};
  \draw[black, line width=0.6pt] (5.850,-3.000) circle (0.12);
  \draw[black, line width=0.6pt] (7.150,-3.000) circle (0.12);
  \draw[black, line width=0.6pt] (8.450,-3.000) circle (0.12);
  \fill[black] (9.750,-3.000) circle (0.04);
  \fill[black] (13.650,-3.000) circle (0.04);
  \node[anchor=west] at (0.05,-3.500) {\small Watermill (Go, NATS)};
  \fill[black] (5.850,-3.500) circle (0.04);
  \fill[black] (7.150,-3.500) circle (0.04);
  \fill[black] (8.450,-3.500) circle (0.04);
  \fill[black] (9.750,-3.500) circle (0.04);
  \fill[black] (13.650,-3.500) circle (0.04);
  \node[anchor=west] at (0.05,-4.000) {\small CAP (.NET, Kafka)};
  \draw[black, line width=0.6pt] (5.850,-4.000) circle (0.12);
  \draw[black, line width=0.6pt] (7.150,-4.000) circle (0.12);
  \draw[black, line width=0.6pt] (8.450,-4.000) circle (0.12);
  \draw[black, line width=0.6pt] (9.750,-4.000) circle (0.12);
  \fill[black] (13.650,-4.000) circle (0.04);
  \node[anchor=west] at (0.05,-4.500) {\small Wolverine (.NET, Kafka)};
  \fill[black] (5.850,-4.500) circle (0.04);
  \fill[black] (7.150,-4.500) circle (0.04);
  \fill[black] (8.450,-4.500) circle (0.04);
  \fill[black] (9.640,-4.610) rectangle (9.860,-4.390);
  \fill[black] (13.650,-4.500) circle (0.04);
  \node[anchor=west] at (0.05,-5.000) {\small MassTransit (.NET, SQL Server)};
  \fill[black] (5.850,-5.000) circle (0.04);
  \fill[black] (7.150,-5.000) circle (0.04);
  \fill[black] (8.450,-5.000) circle (0.04);
  \fill[black] (9.640,-5.110) rectangle (9.860,-4.890);
  \fill[black] (13.650,-5.000) circle (0.04);
  \node[anchor=west] at (0.05,-5.500) {\small NServiceBus (.NET, SQL Server)};
  \fill[black] (5.850,-5.500) circle (0.04);
  \fill[black] (7.150,-5.500) circle (0.04);
  \fill[black] (8.450,-5.500) circle (0.04);
  \fill[black] (9.750,-5.500) circle (0.04);
  \fill[black] (13.650,-5.500) circle (0.04);
  \node[anchor=west] at (0.05,-6.000) {\small Dapr (Go)};
  \draw[black, line width=0.8pt] (7.030,-6.000) -- (7.270,-6.000);
  \draw[black, line width=0.8pt] (8.330,-6.000) -- (8.570,-6.000);
  \draw[black, line width=0.8pt] (9.630,-6.000) -- (9.870,-6.000);
  \draw[black, line width=0.8pt] (13.530,-6.000) -- (13.770,-6.000);
  \node[anchor=west] at (0.05,-6.500) {\small Spring Modulith (Java)};
  \fill[black] (5.850,-6.500) circle (0.04);
  \fill[black] (8.340,-6.610) rectangle (8.560,-6.390);
  \node[anchor=west] at (0.05,-7.000) {\small Eventuate Tram (Java)};
  \fill[black] (5.850,-7.000) circle (0.04);
  \fill[black] (11.050,-7.000) circle (0.04);
  \node[anchor=west] at (0.05,-7.500) {\small Debezium (Java)};
  \draw[black, line width=0.8pt] (5.730,-7.500) -- (5.970,-7.500);
  \fill[black] (11.050,-7.500) circle (0.04);
  \node[anchor=west] at (0.05,-8.000) {\small Ecotone (PHP)};
  \fill[black] (5.850,-8.000) circle (0.04);
  \fill[black] (8.450,-8.000) circle (0.04);
  \node[anchor=west] at (0.05,-8.500) {\small pg-transactional-outbox (Node.js)};
  \fill[black] (5.740,-8.610) rectangle (5.960,-8.390);
  \fill[black] (8.340,-8.610) rectangle (8.560,-8.390);
  \draw[black!60] (0,-8.750) -- (14.3,-8.750);
  \fill[black] (0.1,-9.350) rectangle (0.3,-9.550);
  \node[anchor=west] at (0.4,-9.450) {\small loss in a valid run};
  \draw[black, line width=0.6pt] (5.2,-9.450) circle (0.12);
  \node[anchor=west] at (5.5,-9.450) {\small duplicate effect in a valid run};
  \fill[black] (0.2,-9.950) circle (0.04);
  \node[anchor=west] at (0.4,-9.950) {\small no violation in valid runs};
  \draw[black, line width=0.8pt] (5.080,-9.950) -- (5.320,-9.950);
  \node[anchor=west] at (5.5,-9.950) {\small cells without a valid run};
  \fill[black] (0.09,-10.460) rectangle (0.31,-10.240);
  \draw[black, line width=0.6pt] (0.6,-10.350) circle (0.12);
  \node[anchor=west] at (1.0,-10.350) {\small both marks: both kinds occur in one matrix cell; blank: no cell};
\end{tikzpicture}
}
\caption{Violations by subject configuration and fault family (protocol 1, non-control cells of every arm, valid runs only). Each label gives the library, its platform and, where it is not RabbitMQ or PostgreSQL, the broker or database. A mark can come from any arm. Table~\ref{tab:lossy} and Section~\ref{sec:res-dup} give the cells behind each mark, and Table~\ref{tab:lossy} names the arm of each loss cell.}
\label{fig:matrix}
\end{figure}

\begin{table}[!tbp]
\caption{Non-control cells with a loss verdict (protocol 1). Platform as in Table~\ref{tab:subjects}. Runs: runs with loss out of valid runs. Missing: missing effects summed over the five runs. Orders: orders of the five runs, which differ between fault families. Tier and subclass as in Section~\ref{sec:reporting}: M marked-succeeded, S silent, DL dead-lettered; a dash marks no tier or no subclass. $^{*}$~Inferred from the library's code.}
\label{tab:lossy}
\footnotesize

\centering \begin{tabularx}{\textwidth}{lLlCCCRR}
\toprule
\textbf{Subject} & \textbf{Platform }& \textbf{Cell }& \textbf{Tier} & \textbf{Subclass} & \textbf{Runs} & \textbf{Missing} & \textbf{Orders} \\
\midrule
CAP & .NET & publish point, confirms on & 1 & M & 5/5 & 45 & 5000 \\
CAP & .NET & publish point, defaults & 2 & M & 5/5 & 45 & 5000 \\
CAP & .NET & broker kills, defaults & 2 & M & 5/5 & 1350 & 6000 \\
CAP & .NET & broker kills, confirms on & -- & M & 3/5 & 4 & 6000 \\
Brighter & .NET & broker kills, defaults & 2 & M & 5/5 & 2945 & 6000 \\
Brighter & .NET & database kills & 4 & -- & 5/5 & 10 & 6000 \\
Wolverine & .NET & publish point, defaults & 3 & S & 5/5 & 50 & 5000 \\
Wolverine & .NET & publish point, confirms only & 3 & S & 5/5 & 49 & 5000 \\
Wolverine & .NET & broker kills, defaults & 3 & S & 4/5 & 61 & 6000 \\
Wolverine & .NET & database kills & 4 & DL &5/5 & 15 & 6000 \\
Wolverine & .NET & random kills & -- & S & 1/5 & 1 & 20,000 \\
Wolverine (Kafka) & .NET & database kills & 4 & -- & 5/5 & 27 & 6000 \\
Spring Modulith & Java & broker kills & 3 & M & 5/5 & 7 & 5000 \\
MassTransit & .NET & database kills & 4 & DL &5/5 & 45 & 6000 \\
MassTransit & .NET & publish point, Serializable & 4 & DL &5/5 & 750 & 5000 \\
MassTransit & .NET & outbox delete, Serializable & 4 & DL &5/5 & 685 & 5000 \\
MassTransit (SQL Server) & .NET & database kills & 4 & DL &3/5 & 4 & 6000 \\
pg-transactional-outbox & Node.js & broker kills & 4 & DL $^{*}$ &2/5 & 2 & 5000 \\
pg-transactional-outbox & Node.js & acknowledgment point & 4 & DL $^{*}$ &1/5 & 1 & 5000 \\
\bottomrule
\end{tabularx}

\end{table}

\subsection{Tier 1: CAP Marks Messages as Succeeded Without a Broker Confirm}
\label{sec:res-cap}

With \texttt{PublishConfirms} set to true, CAP 10.0.2 lost messages at the publish point in all five runs. Of the ten kills in each run, 9, 9, 8, 10 and 9 left a missing effect, 45 of 50 kills in total. If the kills are treated as independent, this is a per-kill rate of 0.90, interval $[0.782, 0.967]$. Every lost message is a killed message whose producer had already logged its publication, and all 1000 outbox rows of each run ended in the succeeded state.

\begin{figure}[!tbp]
\centering
\resizebox{\textwidth}{!}{\begin{tikzpicture}[
  font=\small, >={Stealth[length=2mm]},
  head/.style={draw, rounded corners=2pt, align=center, minimum width=26mm, minimum height=9mm, inner sep=3pt},
  msg/.style={->, thick},
  ret/.style={->, dashed},
  lbl/.style={fill=white, inner sep=1pt, align=center, yshift=1.5pt},
  note/.style={draw, fill=white, align=center, font=\footnotesize, inner sep=2pt}]
\foreach \x/\name in {0/{Outbox table\\(PostgreSQL)}, 3.6/{CAP\\dispatcher}, 7.2/{RabbitMQ.Client\\channel}, 10.8/{AMQP\\proxy}, 14.4/{RabbitMQ\\broker}} {
  \node[head] at (\x,0) {\name};
  \draw[black!40] (\x,-0.5) -- (\x,-6.9);
}
\draw[msg] (3.6,-1.1) -- node[lbl, above] {read pending row} (0,-1.1);
\draw[msg] (3.6,-1.9) -- node[lbl, above] {publish} (7.2,-1.9);
\draw[msg] (7.2,-2.7) -- node[lbl, above] {\texttt{basic.publish} frame} (10.8,-2.7);
\node[note] at (10.8,-3.5) {match: frame held,\\kill started};
\draw[ret] (7.2,-3.5) -- node[lbl, above] {returns, no confirm awaited} (3.6,-3.5);
\draw[msg] (3.6,-4.3) -- node[lbl, above] {set state to succeeded} (0,-4.3);
\draw[ret] (10.8,-5.1) -- node[lbl, above] {kill} (3.6,-5.1);
\node at (3.6,-5.1) {\Large$\times$};
\node[note] at (14.4,-5.9) {frame never arrives,\\so no message and\\no \texttt{basic.ack}};
\end{tikzpicture}}
\caption{CAP's publish path with \texttt{PublishConfirms} set to true, as read from CAP 10.0.2 and RabbitMQ.Client 7.2.1. Confirms are enabled on the channel but confirmation tracking is off, so the publish call returns once the client has passed the frame to the writer of its connection, without waiting for the broker's acknowledgment. CAP then marks the message as succeeded. In a publish-point cell the proxy holds the matching frame and kills the application. The figure shows the order of events that loses the message: the succeeded state is stored before the kill takes effect, so the restarted application leaves the message unsent, and the broker never received it. Solid arrows show database accesses, calls and protocol frames, and dashed arrows show the return of the publish call and the kill.}
\label{fig:cap-sequence}
\end{figure}
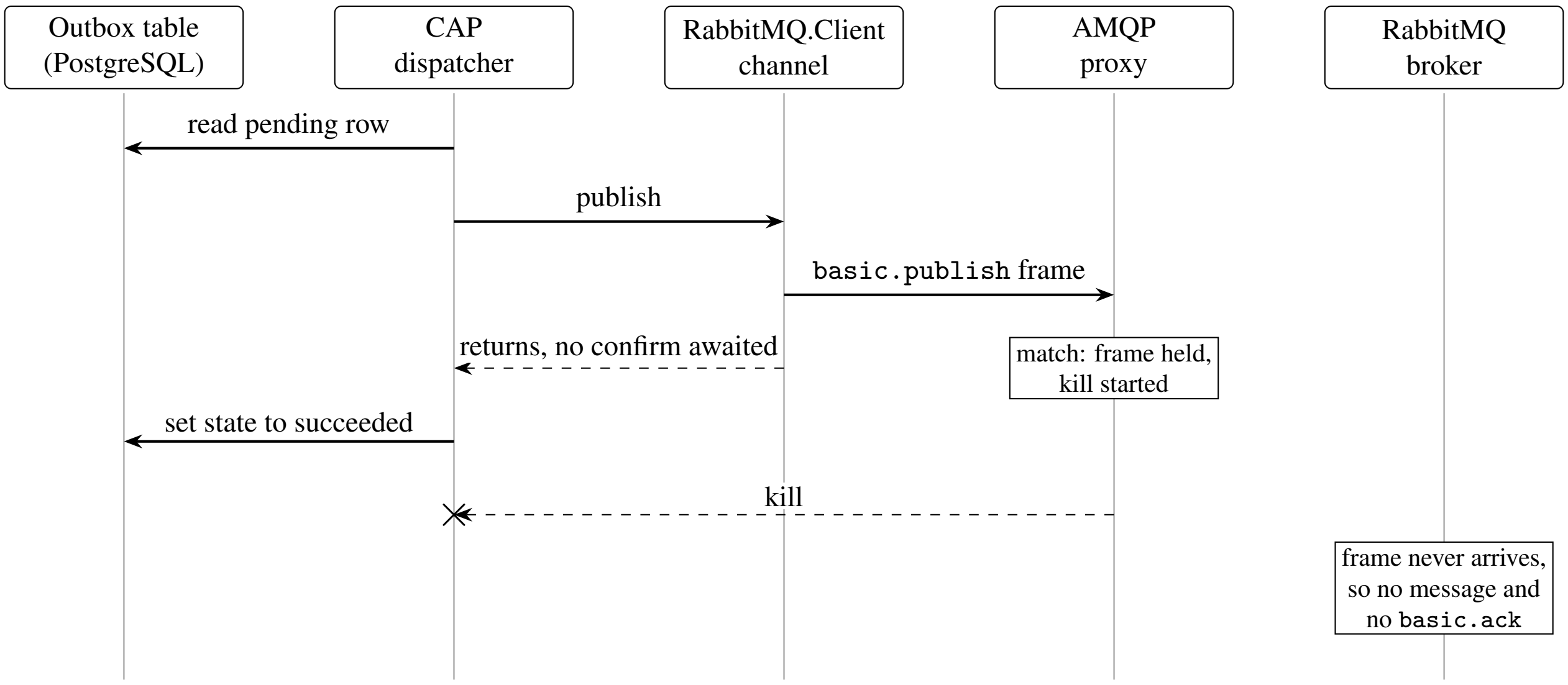

We read the mechanism from the code of the library and of its transport client. The client's \texttt{CreateChannelOptions} take two separate flags, \texttt{publisher\allowbreak Confirmations\allowbreak Enabled} and \texttt{publisher\allowbreak Confirmation\allowbreak Tracking\allowbreak Enabled}. CAP passes the value of \texttt{PublishConfirms} as the first flag and the constant false as the second, and it offers no option that enables tracking. In RabbitMQ.Client 7.2.1, which CAP resolves, \texttt{BasicPublishAsync} awaits the broker's confirm only when tracking is enabled. With tracking off, the call returns once the client has passed the frame to the writer of its connection, and the broker's acknowledgments and rejections play no part in its result. The setting thus enables confirms on the channel, while CAP's message sender still reports the send as successful and writes the state \texttt{Succeeded} as soon as the call returns (Figure~\ref{fig:cap-sequence}).

The crash-point variants support this reading. With the frame forwarded to the broker before the kill, CAP kept every message in five runs, and the kills caused duplicates and no loss (Section~\ref{sec:res-dup}). The loss therefore requires a frame that is lost before it reaches the broker. Under the fault model of Section~\ref{sec:faultmodel}, such a frame models a write lost in transit or a host failure. The documentation states that messages must never be lost \cite{CAPStorage}, and the setting is the one it provides for broker-side safety, so we classify the finding as a Contradiction in tier 1.

With confirms off, the cell gave the same counts, 45 of 50 kills in 5 of 5 runs, as the mechanism predicts.

\subsection{Tier 2: Defaults That Contradict the Documentation}
\label{sec:res-defaults}

\paragraph{Brighter.}

Under broker kills, Brighter lost messages in every run: 2945 of 6000 orders in total, between 404 and 754 per run. The producer's outbox had marked these messages as dispatched, and they were missing at the consumer. Brighter's RabbitMQ gateway publishes with the transient delivery mode unless \texttt{PersistMessages} is set, and this setting defaults to false; the queues were durable in every recorded broker state.

In Brighter 10.8.1 the producer opens its channels with both client flags set, \texttt{publisher\allowbreak Confirmations\allowbreak Enabled} and \texttt{publisher\allowbreak Confirmation\allowbreak Tracking\allowbreak Enabled}, and the outbox marks a message as dispatched in the callback of the broker's acknowledgment. The broker sends that acknowledgment once the queues have accepted the message, and it waits for a disk write only for persistent messages \cite{RabbitMQConfirms}. On a restart it discards transient messages, even in durable queues \cite{RabbitMQQueues}. Confirmed transient messages can therefore disappear in a broker restart. This path can explain at most part of the loss, because Brighter also lost messages with persistent delivery (Section~\ref{sec:res-protocol4}), and the mechanism of the measured loss remains open.

The verdict rests on the measured loss and on the documentation, whatever the mechanism. The outbox documentation states that the pattern ``offers us guaranteed, at least once delivery'', asks consumers to be prepared for it, and recommends the sweeper ``because it keeps trying to send the messages until it succeeds'' \cite{BrighterOutboxPattern,BrighterOutboxSupport}. The end point decides the verdict: the delivery statement promises delivery to consumers and states no persistence condition, while under the default configuration 2945 committed orders never took effect at the consumer. We read the sweeper statement in the same way, as sending until the message is delivered. If success meant the broker's acknowledgment, the sweeper statement would be met, because Brighter stops sending a message once the broker has acknowledged it, and the verdict would rest on the delivery statement alone. We classify the loss as a Contradiction under the default configuration (tier 2, marked-succeeded). The two pages state no version (Section~\ref{sec:threats}).

\paragraph{CAP.}

Under broker kills with the default configuration, CAP lost 1350 of 6000 orders, in all five runs. Messages are published with the persistent delivery mode, and the queues are durable. Publisher confirms are off by default, so CAP marks a message as succeeded without the broker's confirm. A message that the broker has accepted but has yet to write is then lost when the broker stops. The losses fit this path, although the records do not show the state of each lost message at the kill.

With confirms on, the loss fell to 4 orders in 3 of 5 runs, and duplicates appeared in all five runs of that cell. In every run all 1200 outbox rows ended in the succeeded state. As in tier 1, CAP with confirms on marks a message as succeeded before the broker's confirm and treats it as done, so the four orders were lost after CAP considered them published. The code path of tier 1 thus applies to this cell as well. Tier 1 also requires the crash-point variants, which broker kills lack, and the state of these four messages at the kill is unrecorded, so the cell carries no tier.

\subsection{Tier 3: Documented Limitations}
\label{sec:res-documented}

\paragraph{Wolverine.}

At the publish point with its defaults, Wolverine 6.57.0 lost every killed message in all five runs, 50 of 50 (per-kill interval $[0.929, 1.000]$). With publisher confirms enabled and tracking left off, it lost messages in all five runs, 49 of 50 kills (interval $[0.894, 0.999]$). Wolverine exposes both client flags through \texttt{ConfigureChannelCreation}, as \texttt{Publisher\allowbreak Confirmations\allowbreak Enabled} and \texttt{Publisher\allowbreak Confirmation\allowbreak Tracking\allowbreak Enabled}, and leaves both off by default. The durable sending agent deletes the outbox row after the transport's publish call returns, and with tracking off that call returns without the broker's confirm, as for CAP. Wolverine's RabbitMQ documentation states this case and asks for both confirmations and tracking \cite{WolverineRabbitPerformance}, so the arm with confirms only omits a documented requirement.

Under broker kills with the defaults, Wolverine lost 61 orders in 4 of 5 runs by the same mechanism, and both settings together kept every order in five runs. These losses are silent, because no outbox row or success record remains, and we classify them as documented limitations (tier 3).

The same documentation page also says that enabling confirmations alone makes every publish await the broker's acknowledgment. That sentence differs from the behavior of the client version that Wolverine resolves, and we report this as an inconsistency within the documentation.

\paragraph{Spring Modulith.}

Under broker kills, Spring Modulith 2.1.2 lost a small number of messages in every run: 7 in total. The event publications of these messages were recorded as completed although the consumer received none of them. The subject leaves the publisher-confirm type unset, and the Spring AMQP documentation for the template version in use states that publishing is asynchronous and that confirms require a correlated confirm type \cite{SpringAMQPTemplate}. The Spring Modulith sentence that the registry ``guards the externalization against failures during the interaction with the broker'' \cite{SpringModulithEvents} reads as a promise. We record the conflict between the two sources and classify the loss as a documented limitation of the transport configuration (tier 3).

\subsection{Tier 4: Dead-Lettered Messages and Error Handling}
\label{sec:res-masstransit}

\paragraph{MassTransit.}

MassTransit 8.5.12 lost messages under database kills in all five runs on PostgreSQL (45 orders) and in 3 of 5 runs on SQL Server (4 orders). The consumer's transactions failed with transient database errors, and MassTransit's receive pipeline moves a faulted message to the endpoint's error queue and acknowledges the original delivery, which ends its redelivery. In every run the error-queue depth recorded at the end of the run was at least the number of missing orders. Protocol 7 repeated both cells and the two Serializable cells below with the order of every dead-lettered message recorded, and each missing order was among the dead letters of its run (Section~\ref{sec:res-protocol7}). The subjects configure no retry policy, and MassTransit's documented default moves faulted messages to the error queue. Its documentation describes retries as often desirable but optional \cite{MassTransitExceptions}.

The arm with the Serializable isolation level shows the same path at a larger scale. Under PostgreSQL's serializable snapshot isolation, consumer transactions failed with serialization errors and were dead-lettered. This happened in all five runs of the publish-point and outbox-delete cells (750 and 685 orders), and the path is independent of the kills. The fault-free cell of the same arm was censored in protocol 1, and protocol 5, with a longer drain, showed that its losses were dead-lettered as well (Section~\ref{sec:res-protocol5}). With the default isolation level, RepeatableRead, the corresponding cells kept every order, because producer-side conflicts are retried and the consumer transactions commit. We report these losses in tier 4, because they follow from the library's error-handling defaults and the isolation level.

\paragraph{Other Libraries.}

Wolverine moves a failing message to its error queue by default. Its database-kill cell lost 15 orders in all five runs, and its dead-letter count covers these losses. On Kafka, its database-kill cell lost 27 orders in all five runs. For the Kafka transport the run record lacks a dead-letter count, so we place this cell in tier 4 by the same error-handling default and leave its subclass open. Protocol 4 recorded the count, and protocol 7 matched the losses of both Wolverine cells to their dead letters by order.

Brighter's database-kill cell lost 10 orders in five runs. Brighter acknowledges and drops a message when the handler throws and no retry is configured, and we report these losses as tier 4. The library pg-transactional-outbox lost two orders under broker kills and one at the acknowledgment point. Its inbox abandons a message after its configured number of attempts, and we infer that these messages were abandoned (Section~\ref{sec:threats}).

\subsection{Duplicates}
\label{sec:res-dup}

Duplicate effects outside the controls appeared in 27 cells of the default arm, and in 32 when the safe and diagnostic arms are counted. All but one of these results fall into four groups. Each group has a documentation statement of the same behavior, so the four groups are documented limitations.
\begin{itemize}
\item \emph{Inbox off or no inbox.} With the inbox switched off, MassTransit duplicated effects in every run at the acknowledgment, effect and outbox-delete points. Two other versions and three diagnostic variants of the outbox-delete point (the ReadCommitted isolation level and two queue limits) behaved the same way. CAP and CAP on Kafka lack an inbox that suppresses duplicates. They duplicated at the acknowledgment, effect, outbox-mark and post-forward points and under random kills. Under broker kills, CAP on RabbitMQ duplicated only with confirms on (5 of 5 runs), and CAP on Kafka in 2 of 5 runs. CAP's documentation states that it cannot ensure idempotency in these cases \cite{CAPIdempotence}.
\item \emph{Brighter's inbox.} With \texttt{OnceOnly} false, which is Brighter's default, the inbox accepts a repeated message, as its documentation states \cite{BrighterInboxSupport}, and Brighter duplicated effects at the acknowledgment point. With \texttt{OnceOnly} set to true it duplicated effects at the inbox insertion point in all five runs. The same page states that the inbox is not transactional with the handler's state change. Brighter's random-kill cell also duplicated effects in every run.
\item \emph{Expired deduplication windows.} Redelivery after the window had expired produced duplicate effects in all five runs for MassTransit, Wolverine and NServiceBus. Redelivery inside the window produced none, and the acknowledgment cells with the inbox on stayed free of duplicates in every run for these three libraries.
\item \emph{At-least-once delivery.} Rebus duplicated effects at the publish point (4678 duplicate effects over five runs), at the acknowledgment point and under broker and random kills. Rebus states that exactly-once delivery is not possible \cite{RebusDelivery}.
\end{itemize}

The exception is MassTransit with the ReadCommitted isolation level and the inbox on, which produced two duplicate effects in 2 of 5 random-kill runs. The documentation read has no statement for this version and isolation level, so the verdict is U, without a tier.

\subsection{Configurations Without Violations}
\label{sec:res-held}

NServiceBus with PostgreSQL and with SQL Server kept every order and applied each effect once in its default and its safe configurations, in every non-control cell except the expired-window cell, which is designed to produce duplicates. MassTransit with its default isolation level also kept every order and applied each effect once at the publish, outbox-delete, acknowledgment and effect points, under broker and random kills, and in its fault-free cells for three versions. Its exceptions are the database-kill cell of Section~\ref{sec:res-masstransit} and the expired-window cell. Over its non-control cells, NServiceBus kept every message in 65 valid runs with 639 application kills on PostgreSQL and in 30 valid runs with 226 kills on SQL Server.

Eventuate Tram showed no violation in its relay and consumer cells, and Debezium none in its relay cell, while Debezium's consumer cell has no protocol 1 verdict (Section~\ref{sec:res-censored}). The relay cells ran with the inbox on, and the oracle counts effects, so a record that a relay publishes twice appears in the ledgers only when it causes a second effect.

The run records also hold the end offset of the outbox topic. The topic has one partition and starts empty in each run, so its end offset is the number of records published to it. After five relay kills in each run, Debezium's topic held 1388, 1405, 1386, 1626 and 1495 records for 1000 orders, which amounts to 2300 extra records after 25 relay kills. The Debezium runs without relay kills published exactly one record per order, and Eventuate's topic held exactly 1000 records in each of its five relay-kill runs. Debezium documents at-least-once delivery after an abnormal stop, so its republication matches the documentation. The consumer's inbox, keyed by the message identifier that the outbox router sets, suppressed every extra record. The prediction for the secondary group concerned duplicate effects, and their count stayed at zero.

Ecotone showed no violation under broker kills and at the acknowledgment point, and neither did the Watermill JetStream cells that completed. The Kafka transports differ from RabbitMQ at the publish point. CAP and Wolverine on RabbitMQ lost almost every message killed before the frame reached the broker, and on Kafka the same libraries kept every message at the corresponding producer-send point in five runs each. With the frame forwarded, CAP on Kafka duplicated, as on RabbitMQ. Between the two databases, MassTransit's database-kill cell lost fewer orders on SQL Server than on PostgreSQL (Section~\ref{sec:res-masstransit}), and NServiceBus showed no violation on either outside its expired-window cell.

\subsection{Results of the Hypotheses}
\label{sec:res-hyp}

Table~\ref{tab:hyp} gives the result of each hypothesis of protocol 1 (Section~\ref{sec:hypotheses}). A hypothesis is supported where its predicted difference occurred in every configuration it names, and not testable where the frozen cell file has no cell for the comparison. The rule is descriptive and applies to five runs per cell, without a significance test.

\subsection{Liveness}
\label{sec:res-liveness}

Drain times are given as medians over five runs with their interquartile range, and a drain that reaches the timeout counts as at least the timeout. In fault-free runs, MassTransit 8.5.12 drained 2000 orders in a median of 678~s (interquartile range 644 to 705~s), and 8.3.7 in 16~s (15 to 16~s). The ratio of the unrounded medians is 43, and in all 25 pairs of runs the 8.5.12 drain was the longer one (Cliff's $\delta = 1.00$). Version 8.4.1 drained in a median of 771~s. Every drain time includes the ten-second stability window (Section~\ref{sec:quiescence}), so the short drains lie close to their floor, and the ratio understates the difference in the time spent draining.

The isolation-level part of the hypothesis is untestable as frozen, because the cell file lacks a fault-free ReadCommitted cell at 4000 orders, which protocol 3 adds (Section~\ref{sec:res-protocol3}). At 1000 orders, outside the hypothesis, the default isolation level drained in 317~s and ReadCommitted in 16~s. The Serializable cell with 2000 orders reached the 3000~s limit in both runs and was censored.

Consumer kills lengthened Wolverine's drain in all six consumer-kill cells, on the median and in every run. The hypothesis set a threshold of 60~s, and the smallest increase in a run was 130~s. Against a median of 16~s for 1000 orders in fault-free runs, the drain took 153 and 155~s with kills at the acknowledgment point. It took 621 to 651~s with kills at the effect insert and at the inbox-handled point, with and without the eager inbox. The same holds for the expired-window cell, which also kills the consumer at the acknowledgment point (median 1305~s).

\begin{table}[!tbp]
\caption{Results of the protocol 1 hypotheses. Counts are missing or duplicate effects over five runs; per-kill counts are out of 50 kills.}
\label{tab:hyp}

\footnotesize
\begin{tabularx}{\linewidth}{@{}P{2.4cm}>{\raggedright\arraybackslash}XP{3.6cm}@{}}
\toprule
\textbf{Hypothesis} & \textbf{Result }& \textbf{Verdict }\\
\midrule
Producer & Outbox on 0 of 50 against 50 of 50 off for MassTransit, NServiceBus, Brighter and Rebus on RabbitMQ and for MassTransit and NServiceBus on SQL Server. Wolverine 50 of 50 with the outbox on and 50 of 50 in the control (62 missing effects); 0 of 50 with confirms and tracking (protocol 3). CAP's control kills at the outbox write instead of the publish point; CAP lost 45 of 50 with the outbox on. & Supported for six configurations; not for Wolverine; not testable for CAP \\ \addlinespace[2pt]
Broker & CAP 1350 missing in 5 of 5 runs with confirms off, against 4 in 3 of 5 with confirms on. Wolverine 61 in 4 of 5 with its defaults, against none in five runs with confirms and tracking, which its safe arm changes together. & Supported \\ \addlinespace[2pt]
Consumer & No duplicate effect at the acknowledgment point with the inbox on in the eleven configurations whose inbox is documented to prevent them; every inbox-off control duplicated in every run. Brighter's default (\texttt{OnceOnly} false) duplicated, as documented for that default (Section~\ref{sec:res-dup}). & Supported \\ \addlinespace[2pt]
Inbox insertion & Brighter duplicated effects in 5 of 5 runs. & Supported \\ \addlinespace[2pt]
Producer duplicates & MassTransit: no duplicate after a post-forward kill with the inbox on, duplicates after an outbox-delete kill with the inbox off. Wolverine: no duplicate after a post-forward kill with the inbox on; its outbox-delete cell with the inbox off exists only in protocol 3, where it duplicated in 5 of 5 runs. CAP has no suppressing inbox and duplicates in both cases. & Supported for MassTransit; Wolverine half tested \\ \addlinespace[2pt]
Liveness & MassTransit 8.5.12 against 8.3.7 in fault-free runs: median 678~s against 16~s (Cliff's $\delta=1.00$). No fault-free ReadCommitted cell at 4000 orders (protocol 3 adds it). Consumer kills lengthened Wolverine's drain in all six cells and every run (Section~\ref{sec:res-liveness}). & Versions and kills supported; isolation not testable \\ \addlinespace[2pt]
Deduplication window & As predicted for MassTransit, Wolverine and NServiceBus (Section~\ref{sec:res-dup}). & Supported \\ \addlinespace[2pt]
Secondary group & Spring Modulith lost messages under broker kills. Relay kills produced no duplicate effect for Eventuate or Debezium; Debezium republished records after relay kills, and the inbox suppressed them (Section~\ref{sec:res-held}). & Supported for Spring Modulith; not supported for the relays \\
\bottomrule
\end{tabularx}

\end{table}

\begin{figure}[!tbp]
\centering
\begin{tikzpicture}[x=1cm,y=1cm]
  \draw[black!12] (6.000, -0.450) -- (6.000, 9.920);
  \draw[black!12] (7.387, -0.450) -- (7.387, 9.920);
  \draw[black!12] (8.907, -0.450) -- (8.907, 9.920);
  \draw[black!12] (10.293, -0.450) -- (10.293, 9.920);
  \draw[black!12] (11.813, -0.450) -- (11.813, 9.920);
  \draw[black!12] (13.200, -0.450) -- (13.200, 9.920);
  \draw[black!60] (6.000, -0.450) -- (13.200, -0.450);
  \draw[black!60] (6.000, -0.450) -- (6.000, -0.550);
  \node[anchor=north] at (6.000, -0.570) {\footnotesize 10};
  \draw[black!60] (7.387, -0.450) -- (7.387, -0.550);
  \node[anchor=north] at (7.387, -0.570) {\footnotesize 30};
  \draw[black!60] (8.907, -0.450) -- (8.907, -0.550);
  \node[anchor=north] at (8.907, -0.570) {\footnotesize 100};
  \draw[black!60] (10.293, -0.450) -- (10.293, -0.550);
  \node[anchor=north] at (10.293, -0.570) {\footnotesize 300};
  \draw[black!60] (11.813, -0.450) -- (11.813, -0.550);
  \node[anchor=north] at (11.813, -0.570) {\footnotesize 1000};
  \draw[black!60] (13.200, -0.450) -- (13.200, -0.550);
  \node[anchor=north] at (13.200, -0.570) {\footnotesize 3000};
  \node[anchor=north] at (9.600, -0.950) {\footnotesize drain time (s, log scale)};
  \node[anchor=east] at (5.600, 9.300) {\small NServiceBus (.NET, SQL Server)\hspace{0.12cm}\footnotesize $n{=}25$};
  \draw[black!60] (6.384, 9.300) -- (6.442, 9.300);
  \draw[black!60] (7.067, 9.300) -- (8.514, 9.300);
  \draw[black!60] (6.384, 9.220) -- (6.384, 9.380);
  \draw[black!60] (8.514, 9.220) -- (8.514, 9.380);
  \draw[black, fill=black!15] (6.442, 9.160) rectangle (7.067, 9.440);
  \draw[black, line width=1pt] (6.779, 9.160) -- (6.779, 9.440);
  \node[anchor=east] at (5.600, 8.680) {\small MassTransit (.NET, SQL Server)\hspace{0.12cm}\footnotesize $n{=}25$};
  \draw[black!60] (6.386, 8.680) -- (6.591, 8.680);
  \draw[black!60] (7.683, 8.680) -- (8.731, 8.680);
  \draw[black!60] (6.386, 8.600) -- (6.386, 8.760);
  \draw[black!60] (8.731, 8.600) -- (8.731, 8.760);
  \draw[black, fill=black!15] (6.591, 8.540) rectangle (7.683, 8.820);
  \draw[black, line width=1pt] (7.004, 8.540) -- (7.004, 8.820);
  \node[anchor=east] at (5.600, 8.060) {\small Watermill (Go, NATS)\hspace{0.12cm}\footnotesize $n{=}35$};
  \draw[black!60] (6.244, 8.060) -- (6.321, 8.060);
  \draw[black!60] (9.834, 8.060) -- (10.083, 8.060);
  \draw[black!60] (6.244, 7.980) -- (6.244, 8.140);
  \draw[black!60] (10.083, 7.980) -- (10.083, 8.140);
  \draw[black, fill=black!15] (6.321, 7.920) rectangle (9.834, 8.200);
  \draw[black, line width=1pt] (7.542, 7.920) -- (7.542, 8.200);
  \node[anchor=east] at (5.600, 7.440) {\small Rebus (.NET)\hspace{0.12cm}\footnotesize $n{=}22$};
  \draw[black!60] (6.395, 7.440) -- (7.681, 7.440);
  \draw[black!60] (8.303, 7.440) -- (8.581, 7.440);
  \draw[black!60] (6.395, 7.360) -- (6.395, 7.520);
  \draw[black!60] (8.581, 7.360) -- (8.581, 7.520);
  \draw[black, fill=black!15] (7.681, 7.300) rectangle (8.303, 7.580);
  \draw[black, line width=1pt] (7.929, 7.300) -- (7.929, 7.580);
  \node[anchor=east] at (5.600, 6.820) {\small pg-transactional-outbox (Node.js)\hspace{0.12cm}\footnotesize $n{=}10$};
  \draw[black!60] (6.523, 6.820) -- (6.528, 6.820);
  \draw[black!60] (8.653, 6.820) -- (8.696, 6.820);
  \draw[black!60] (6.523, 6.740) -- (6.523, 6.900);
  \draw[black!60] (8.696, 6.740) -- (8.696, 6.900);
  \draw[black, fill=black!15] (6.528, 6.680) rectangle (8.653, 6.960);
  \draw[black, line width=1pt] (7.953, 6.680) -- (7.953, 6.960);
  \node[anchor=east] at (5.600, 6.200) {\small Ecotone (PHP)\hspace{0.12cm}\footnotesize $n{=}10$};
  \draw[black!60] (7.592, 6.200) -- (7.684, 6.200);
  \draw[black!60] (8.747, 6.200) -- (8.756, 6.200);
  \draw[black!60] (7.592, 6.120) -- (7.592, 6.280);
  \draw[black!60] (8.756, 6.120) -- (8.756, 6.280);
  \draw[black, fill=black!15] (7.684, 6.060) rectangle (8.747, 6.340);
  \draw[black, line width=1pt] (8.313, 6.060) -- (8.313, 6.340);
  \node[anchor=east] at (5.600, 5.580) {\small NServiceBus (.NET)\hspace{0.12cm}\footnotesize $n{=}55$};
  \draw[black!60] (6.603, 5.580) -- (6.941, 5.580);
  \draw[black!60] (8.521, 5.580) -- (12.143, 5.580);
  \draw[black!60] (6.603, 5.500) -- (6.603, 5.660);
  \draw[black!60] (12.143, 5.500) -- (12.143, 5.660);
  \draw[black, fill=black!15] (6.941, 5.440) rectangle (8.521, 5.720);
  \draw[black, line width=1pt] (8.440, 5.440) -- (8.440, 5.720);
  \node[anchor=east] at (5.600, 4.960) {\small Spring Modulith (Java)\hspace{0.12cm}\footnotesize $n{=}10$};
  \draw[black!60] (7.535, 4.960) -- (7.570, 4.960);
  \draw[black!60] (9.333, 4.960) -- (9.403, 4.960);
  \draw[black!60] (7.535, 4.880) -- (7.535, 5.040);
  \draw[black!60] (9.403, 4.880) -- (9.403, 5.040);
  \draw[black, fill=black!15] (7.570, 4.820) rectangle (9.333, 5.100);
  \draw[black, line width=1pt] (8.715, 4.820) -- (8.715, 5.100);
  \node[anchor=east] at (5.600, 4.340) {\small Wolverine (.NET)\hspace{0.12cm}\footnotesize $n{=}75$};
  \draw[black!60] (6.495, 4.340) -- (6.552, 4.340);
  \draw[black!60] (11.223, 4.340) -- (12.162, 4.340);
  \draw[black!60] (6.495, 4.260) -- (6.495, 4.420);
  \draw[black!60] (12.162, 4.260) -- (12.162, 4.420);
  \draw[black, fill=black!15] (6.552, 4.200) rectangle (11.223, 4.480);
  \draw[black, line width=1pt] (8.752, 4.200) -- (8.752, 4.480);
  \node[anchor=east] at (5.600, 3.720) {\small Debezium (Java)\hspace{0.12cm}\footnotesize $n{=}5$};
  \draw[black!60] (8.653, 3.720) -- (8.675, 3.720);
  \draw[black!60] (8.881, 3.720) -- (9.046, 3.720);
  \draw[black!60] (8.653, 3.640) -- (8.653, 3.800);
  \draw[black!60] (9.046, 3.640) -- (9.046, 3.800);
  \draw[black, fill=black!15] (8.675, 3.580) rectangle (8.881, 3.860);
  \draw[black, line width=1pt] (8.864, 3.580) -- (8.864, 3.860);
  \node[anchor=east] at (5.600, 3.100) {\small Wolverine (.NET, Kafka)\hspace{0.12cm}\footnotesize $n{=}39$};
  \draw[black!60] (7.481, 3.100) -- (8.813, 3.100);
  \draw[black!60] (10.765, 3.100) -- (11.427, 3.100);
  \draw[black!60] (7.481, 3.020) -- (7.481, 3.180);
  \draw[black!60] (11.427, 3.020) -- (11.427, 3.180);
  \draw[black, fill=black!15] (8.813, 2.960) rectangle (10.765, 3.240);
  \draw[black, line width=1pt] (9.081, 2.960) -- (9.081, 3.240);
  \node[anchor=east] at (5.600, 2.480) {\small MassTransit (.NET)\hspace{0.12cm}\footnotesize $n{=}105$};
  \draw[black!60] (6.404, 2.480) -- (8.530, 2.480);
  \draw[black!60] (10.444, 2.480) -- (12.279, 2.480);
  \draw[black!60] (6.404, 2.400) -- (6.404, 2.560);
  \draw[black!60] (12.279, 2.400) -- (12.279, 2.560);
  \draw[black, fill=black!15] (8.530, 2.340) rectangle (10.444, 2.620);
  \draw[black, line width=1pt] (9.295, 2.340) -- (9.295, 2.620);
  \node[anchor=east] at (5.600, 1.860) {\small Brighter (.NET)\hspace{0.12cm}\footnotesize $n{=}45$};
  \draw[black!60] (7.536, 1.860) -- (9.053, 1.860);
  \draw[black!60] (9.518, 1.860) -- (10.406, 1.860);
  \draw[black!60] (7.536, 1.780) -- (7.536, 1.940);
  \draw[black!60] (10.406, 1.780) -- (10.406, 1.940);
  \draw[black, fill=black!15] (9.053, 1.720) rectangle (9.518, 2.000);
  \draw[black, line width=1pt] (9.504, 1.720) -- (9.504, 2.000);
  \node[anchor=east] at (5.600, 1.240) {\small CAP (.NET)\hspace{0.12cm}\footnotesize $n{=}60$};
  \draw[black!60] (6.494, 1.240) -- (8.842, 1.240);
  \draw[black!60] (10.155, 1.240) -- (10.430, 1.240);
  \draw[black!60] (6.494, 1.160) -- (6.494, 1.320);
  \draw[black!60] (10.430, 1.160) -- (10.430, 1.320);
  \draw[black, fill=black!15] (8.842, 1.100) rectangle (10.155, 1.380);
  \draw[black, line width=1pt] (10.080, 1.100) -- (10.080, 1.380);
  \node[anchor=east] at (5.600, 0.620) {\small CAP (.NET, Kafka)\hspace{0.12cm}\footnotesize $n{=}50$};
  \draw[black!60] (7.449, 0.620) -- (9.942, 0.620);
  \draw[black!60] (10.959, 0.620) -- (11.399, 0.620);
  \draw[black!60] (7.449, 0.540) -- (7.449, 0.700);
  \draw[black!60] (11.399, 0.540) -- (11.399, 0.700);
  \draw[black, fill=black!15] (9.942, 0.480) rectangle (10.959, 0.760);
  \draw[black, line width=1pt] (10.143, 0.480) -- (10.143, 0.760);
  \node[anchor=east] at (5.600, 0.000) {\small Eventuate Tram (Java)\hspace{0.12cm}\footnotesize $n{=}10$};
  \draw[black!60] (8.692, 0.000) -- (8.699, 0.000);
  \draw[black!60] (11.400, 0.000) -- (11.493, 0.000);
  \draw[black!60] (8.692, -0.080) -- (8.692, 0.080);
  \draw[black!60] (11.493, -0.080) -- (11.493, 0.080);
  \draw[black, fill=black!15] (8.699, -0.140) rectangle (11.400, 0.140);
  \draw[black, line width=1pt] (10.656, -0.140) -- (10.656, 0.140);
\end{tikzpicture}

\caption{Drain times of the valid non-control runs with a fault, by subject configuration, labeled as in Figure~\ref{fig:matrix}. Boxes span the first to third quartile with the median inside; whiskers reach the minimum and maximum; $n$ is the number of runs. The rows pool cells with different order counts and fault families. A row is read as the time after which a missing effect could be declared lost in that configuration, because a loss verdict requires the end of the drain.}
\label{fig:drain}
\end{figure}
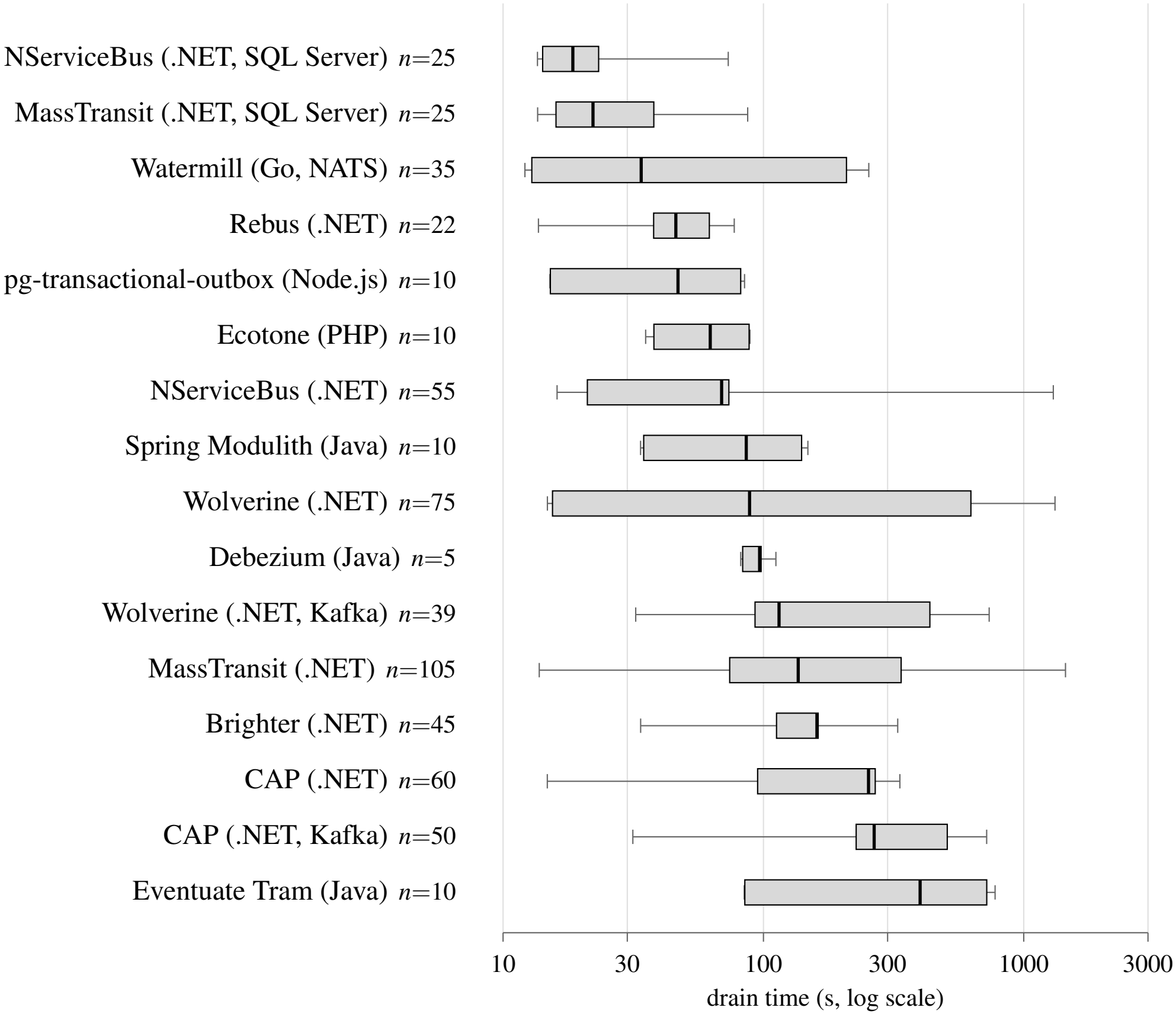

Figure~\ref{fig:drain} gives the range of the answer to RQ4. Each row is a subject configuration, and its box shows how long the runs with a fault took to settle after the end of production. The medians differ by a factor of about 20 between configurations, from 18.5~s for NServiceBus on SQL Server to 400~s for Eventuate Tram, and the single runs in the figure differ by two orders of magnitude, from 12.1~s to 1446~s. The longest drains were in the expired-window cells, which withhold an acknowledgment for 90~s by design (up to 1298~s for NServiceBus, 1319~s for Wolverine and 1328~s for MassTransit), and in MassTransit's two Serializable crash-point cells (up to 1446~s). The rows pool cells with different order counts and fault families, so the figure shows the spread and ranks no library. Its significance is for the verdicts: until the drain ends, a missing effect cannot be told apart from a late one, so in these runs a loss could be declared only after up to 24 min. The like-for-like comparisons are those above, version 8.5.12 against 8.3.7 and Wolverine with and without consumer kills. Over all 736 valid runs with a fault, controls included, drains ranged from 12.0~s, in a Watermill control run, to 1446~s, in MassTransit's Serializable publish-point cell.

The exploratory comparison of effect order is reported with protocol 4, because the protocol 1 records lack the order in which effects were applied (Section~\ref{sec:res-protocol4}).

\subsection{Censored, Undecided and Invalid Cells}
\label{sec:res-censored}

Of the 925 scheduled runs of protocol 1 (185 cells with five seeds), the stopped Dapr family accounts for 64 unexecuted runs, which leaves 861 in scope. After two consecutive drain timeouts, two harness errors or an attempt below its kill target, the stopping rules of the protocol left 26 seeds of eight cells unrun, and five attempts were repeated. Of the resulting 840 run records, nine were undecided because they stayed short of quiescence, six ended in a harness error, two were incomplete and two fell below the kill target, which leaves 821 valid runs. In the nine undecided runs, duplicate effects are permanent outcomes, because effect rows are only inserted, while effects missing at the timeout give no loss verdict.

The Dapr family stopped after its duplicate control stayed short of quiescence. The control recorded 49 duplicated orders with 50 duplicate effects and no missing effect, but the drain ended with deliveries that the sidecar still held unacknowledged. Under the frozen rule the family's remaining 64 runs were skipped, and so was the planned exploratory comparison of Dapr's two component profiles.

Four cells were censored after two consecutive drain timeouts: the fault-free MassTransit Serializable cell, the Rebus database-kill cell, and the two Watermill cells on NATS JetStream that vary the acknowledgment wait. The two MassTransit runs had 846 and 957 effects missing at the timeout, and one of them recorded a duplicate effect. The Rebus cell has two decided runs that kept every order, and in its two censored runs the 16 and 10 effects missing at the timeout equaled the number of messages in its error queue. The Watermill cells set a handler time of 35~s against a 30~s acknowledgment wait, so JetStream redelivers a message while its handler still runs \cite{Das2026}. Both cells were still draining at their 600~s limit. With the inbox off, each run recorded 19 duplicate effects (Section~\ref{sec:res-oracle}) and none missing; with the inbox on, each ended with two effects missing and no duplicate.

Three Wolverine cells lack a valid protocol 1 run. The batched consumer inbox inserts and Kafka outbox deletes gave far fewer statement matches than orders, so the crash points fired fewer times than the frozen limit. One Debezium cell stopped on a harness error, and one Wolverine random-kill run on Kafka is invalid, which leaves its cell four valid runs. In both cases the harness read a consumer group without members or rows as missing. Protocol 2 reruns the three Wolverine cells and the Debezium cell with corrected schedules and a corrected group reading. Two SQL Server runs cut off by host restarts are recorded as invalid and were rerun with the same seed.

\subsection{Protocol 2}
\label{sec:res-v2}

In protocol 2 (Section~\ref{sec:versions}), each of these four cells has five seeds, and every protocol 1 verdict stands. A pilot ran each cell once with seed 1 and reached ten fires without a harness error, and the protocol was frozen before the official runs. The three Wolverine cells gave five valid runs each, free of loss and of phantom and duplicate effects over at least 50 kills per cell. The Debezium cell gave one valid run, free of violations, and its second seed ended twice in a harness error, because the corrected group reading still treated an empty output as a missing group. The planner stopped the cell, so it has no protocol 2 verdict, and the reading stayed as frozen. Protocol 5 gave it five valid runs.

\subsection{Exploratory Protocols 3 to 7}
\label{sec:res-protocol3}
\label{sec:res-protocol4}
\label{sec:res-protocol5}
\label{sec:res-protocol6}
\label{sec:res-protocol7}

Protocols 3 to 7 add cells for questions that protocol 1 left untested, undecided or settled only by count (Section~\ref{sec:versions}). Each was frozen after a pilot, and its predictions were stated before its official runs. Tables~\ref{tab:explore} and~\ref{tab:deadletters} list the results of the 120 official runs, of which 119 are valid and one is censored. Five attempts that were cut off, overlapped another timing-sensitive run or lost part of their event log were rerun, and they stay in the records.

Three results change the reading of protocol 1. First, the fault-free MassTransit Serializable cell and the Rebus database-kill cell, both censored in protocol 1, reached quiescence. Their losses lie within the depth of the error queue, so both are classed by count as dead-lettered losses (tier 4). Protocol 7 confirmed the Rebus losses by order. The MassTransit cell also produced single duplicate effects, for which no documentation statement was found. Second, Debezium's consumer cell has five valid runs in protocol 5, all free of violations.

Third, Brighter lost more messages under a graceful broker stop than under a broker kill, 1929 in four valid runs against 1196 in five. As the protocol 5 prediction states, this weakens the explanation that the broker had accepted the messages but had yet to write them. The producer code rules out an early success mark: Brighter marks a message as dispatched after the broker's acknowledgment, and a negative acknowledgment or a lost channel leaves the row undispatched for the outbox sweeper to send again (Section~\ref{sec:res-defaults}). In this respect Brighter differs from CAP. For CAP, the protocol 5 counter cells lost 1398 orders with confirms off and 6 with confirms on. With confirms on, the sampled counters showed every published message confirmed, to within one, before each kill. Section~\ref{sec:threats} discusses the open causes of both results.

Protocol 6 tests three conditions of protocol 1. With quorum queues, CAP's default configuration lost 10 orders under broker kills, against 1350 with classic queues in protocol 1. In this unpaired comparison across protocols, most of its broker-kill loss is therefore associated with the queue type. The prediction of a loss of similar size failed, while the prediction of loss in at least 4 of 5 runs held. Brighter with persistent delivery lost about as much with quorum queues as with classic queues (1285 against 1196), against the prediction that the loss would disappear. The loss thus persisted with both queue types, and a mechanism specific to classic queues cannot explain all of it.

\begin{table}[!tbp]
\caption{Exploratory cells of protocols 3 to 6, five seeds each. P: protocol. In the Result column, lost counts are missing effects over the valid runs. Prediction: whether the prediction stated before the official runs held; none: the protocol predicted no direction.}
\label{tab:explore}

\footnotesize
\begin{tabularx}{\linewidth}{@{}cP{5.4cm}LP{1.75cm}@{}}
\toprule
\textbf{P} & \textbf{Cell }& \textbf{Result} & \textbf{Prediction }\\
\midrule
3 & Wolverine (.NET), publish point, confirms and tracking on & 0 of 50 killed messages lost (upper bound 0.071), no duplicate; with the defaults 50 of 50 & held \\ \addlinespace[2pt]
3 & Wolverine (.NET), outbox delete, inbox off & duplicates in 5/5 runs (47) & held \\ \addlinespace[2pt]
3 & MassTransit 8.5.12 (.NET), ReadCommitted, 4000 orders, fault-free & drain median 14.0~s against 1612~s for the default (ratio 115, Cliff's $\delta=1.00$; unpaired) & held \\ \addlinespace[2pt]
4 & Brighter (.NET), persistent delivery, broker kills & 1196 of 6000 lost in 4/5 runs (transient default: 2945) & held \\ \addlinespace[2pt]
4 & Wolverine (.NET, Kafka), database kills & 37 lost in 5/5 runs, in every run at most the dead letters (47 in total) & held \\ \addlinespace[2pt]
4 & pg-transactional-outbox (Node.js), broker kills and acknowledgment & no loss and no abandoned inbox row in 10 runs & held \\ \addlinespace[2pt]
4 & MassTransit 8.5.12 (.NET), fault-free, insert order of the effect rows recorded & 378 to 399 of 1000 effects inserted directly after an effect with a higher sequence number (median 391) & none \\ \addlinespace[2pt]
5 & MassTransit (.NET), Serializable, 2000 orders, fault-free, drain limit 6000~s & quiescent in 5/5 runs (median 4623~s); 1432 lost in 5/5, in every run within the error-queue depth (1571 to 1765); one duplicate in 4/5 & held \\ \addlinespace[2pt]
5 & Rebus (.NET), database kills, error queue not counted as pending & 27 lost in 3/5 runs, in every run within the error-queue depth & held \\ \addlinespace[2pt]
5 & Debezium (Java), consumer acknowledgment & 5/5 valid runs; no loss or duplicate in 50 kills & held \\ \addlinespace[2pt]
5 & Brighter (.NET), persistent delivery, graceful broker stop & 1929 lost in 4 valid runs (200 to 1081); one run censored & not held \\ \addlinespace[2pt]
5 & CAP (.NET), broker kills, broker counters, confirms off and on & off: 1398 lost in 5/5 runs; on: 6 lost in 3/5, duplicates in 5/5 & none \\ \addlinespace[2pt]
6 & CAP (.NET), broker kills, defaults, quorum queues & 10 of 6000 lost in 5/5 runs (classic queues in protocol 1: 1350); duplicates in 5/5 & partly held \\ \addlinespace[2pt]
6 & Brighter (.NET), persistent delivery, broker kills, quorum queues & 1285 of 6000 lost in 5/5 runs (classic queues in protocol 4: 1196) & not held \\ \addlinespace[2pt]
6 & MassTransit (.NET), database kills, documented retry policy & no loss in 5/5 runs (without retries in protocol 1: 45 in 5/5); retries in the application log of every run & partly held \\\bottomrule
\end{tabularx}

\end{table}

MassTransit with the retry policy of its documentation kept every order under database kills, its consumer logged retries in every run, and the predicted remaining dead letters were absent. The loss of this cell was thus absent with a documented setting that the default configuration leaves off; the other MassTransit loss cells were not rerun with it.

Protocol 7 repeated seven cells with dead-lettered losses and matched each missing order by its identifier to the dead letters of the same run (Table~\ref{tab:deadletters}). The protocol 1 subclass counts keep their bounds. In all 35 valid runs, the harness read every message of the error queue or dead-letter table and left the queue or table unchanged, and every message carried exactly one order of its run. A missing order occurred in 29 of the 35 runs, and every missing order was among the dead letters of its run, as predicted.

The error queues also held orders that had taken effect, as predicted for the MassTransit cell on PostgreSQL, the Wolverine cell on RabbitMQ and the two Serializable cells. In the Serializable cells, 4602 and 4583 messages carried 3412 and 3402 distinct orders, of which 2589 and 2599, about three quarters, had taken effect. The error queues of the SQL Server and Kafka cells, which had no such prediction, also held a few such orders, and in the Rebus cell the error queue held exactly the lost orders. In six of the seven cells, the depth of the error queue therefore overstated the number of missing orders. Replaying such a queue in full would redeliver orders that have already taken effect, and a consumer without deduplication would apply them twice. The exception headers name database-client exceptions and, for some messages, \texttt{System.IO.EndOfStreamException} or \texttt{System.ObjectDisposedException}. The counts per type are in the artifact.

\begin{table}[!tbp]
\caption{Protocol 7: lost orders matched to the dead letters of their run, five seeds per cell, summed over the valid runs. Runs: runs with loss out of valid runs. Matched: lost orders among the dead letters of their run. Messages: dead letters read. Orders: distinct orders they carry. Effect: those orders that took effect. Every prediction held.}

\label{tab:deadletters}
\footnotesize
\begin{tabularx}{\linewidth}{@{}Lcrrrrr@{}}
\toprule
\textbf{Cell} & \textbf{Runs} & \textbf{Lost} & \textbf{Matched} & \textbf{Messages} & \textbf{Orders} & \textbf{Effect} \\
\midrule
MassTransit (.NET), database kills & 4/5 & 7 & 7 & 8 & 8 & 1 \\
MassTransit (.NET, SQL Server), database kills & 4/5 & 4 & 4 & 6 & 6 & 2 \\
MassTransit (.NET), publish point, Serializable & 5/5 & 823 & 823 & 4602 & 3412 & 2589 \\
MassTransit (.NET), outbox delete, Serializable & 5/5 & 803 & 803 & 4583 & 3402 & 2599 \\
Wolverine (.NET), database kills & 5/5 & 12 & 12 & 22 & 22 & 10 \\
Wolverine (.NET, Kafka), database kills & 4/5 & 30 & 30 & 39 & 39 & 9 \\
Rebus (.NET), database kills, error queue not counted as pending & 2/5 & 20 & 20 & 20 & 20 & 0 \\
\bottomrule
\end{tabularx}

\end{table}

\FloatBarrier
\section{Discussion}
\label{sec:discussion}

\subsection{Answers to the Research Questions}

\emph{RQ1 (delivery).} With the outbox on, no loss was attributable to the kills at the producer's database steps in the six libraries tested there (CAP, Brighter, NServiceBus, Watermill, MassTransit and Wolverine). The losses of MassTransit's Serializable arm in its outbox-delete cell arose in the consumer (Section~\ref{sec:res-masstransit}). At the publish point, MassTransit, NServiceBus, Brighter and Rebus kept all 50 killed messages, while CAP and Wolverine on RabbitMQ lost 45 and 50 of them. Wolverine with confirms and tracking, as documented, kept all 50 in an exploratory follow-up. Under broker kills, the losses followed the delivery mode and the confirm settings. Every observed consumer effect corresponded to a committed order (Sections~\ref{sec:res-oracle} and~\ref{sec:threats}).

\emph{RQ2 (deduplication).} With the inbox on and redelivery inside the deduplication window, the eleven configurations whose inbox is documented to prevent duplicates applied each effect once at the acknowledgment point. Duplicates came from switched-off or missing inboxes, expired windows and Brighter's non-transactional inbox insertion, and all but one of these duplicate results match a documentation statement (Section~\ref{sec:res-dup}). Idempotent handlers are therefore needed whenever the library documents no inbox or a redelivery can arrive after its window closes.

\emph{RQ3 (documentation).} CAP and Brighter contradict explicit statements of their own documentation (Tables~\ref{tab:rq3} and~\ref{tab:evidence}). Wolverine and Spring Modulith document the conditions of their losses, most duplicates are documented limitations, and the losses under database kills depend on error handling. NServiceBus lost no message in the tested cells and duplicated effects only after a designed window expiry. MassTransit with its default isolation level kept its documented guarantees except where its error handling or a designed window expiry decided the outcome. These verdicts describe the tested versions and configurations, and five runs free of violations leave a 95\% upper confidence limit of 0.522 on the run-level violation probability.

\emph{RQ4 (liveness).} Among the valid protocol 1 runs with a fault, controls included, draining took from 12~s to 24 min. Drains that reached the timeout, as in the censored cells, are reported separately (Section~\ref{sec:res-censored}). In fault-free runs, MassTransit 8.5.12 drained 43 times more slowly than 8.3.7, and consumer kills lengthened Wolverine's drain by at least 130~s in every run.

\begin{table}[!tbp]
\caption{Verdicts against the documentation per library. The two middle columns hold the pre-registered protocol 1 verdicts; the last column holds what the annex and exploratory protocols added, which changes no protocol 1 verdict. Platform as in Table~\ref{tab:subjects}. Verdicts and tiers as in Section~\ref{sec:reporting}: D, the documentation describes the behavior as possible; U, the documentation read has no statement for the behavior; ``no violation'' means none in the valid runs of the cells tested. $^\dagger$~The documentation pages read carry a version 9 notice, and the subject pins 8.5.12. $^\ddagger$~The two pages behind the contradiction state no version.}
\label{tab:rq3}

\footnotesize
\begin{tabularx}{\linewidth}{@{}P{2.5cm}P{1.5cm}LLL@{}}
\toprule
\textbf{Library} & \textbf{Platform} & \textbf{Loss (Protocol 1)} & \textbf{Duplicate Effects (Protocol 1) }& \textbf{Protocols 2 to 7} \\
\midrule
CAP (RabbitMQ, Kafka) & .NET & Contradiction: confirm setting (tier 1), confirms off by default (tier 2); none at the Kafka send point & D: no suppressing inbox & Protocol 5: with confirms on, the sampled counters showed every publish confirmed, to within one, before each kill; protocol 6: 10 lost with quorum queues instead of 1350 \\ \addlinespace[2pt]
Brighter $^\ddagger$ & .NET & Contradiction: transient delivery by default (tier 2); tier 4 under database kills & D: non-transactional inbox insertion; \texttt{OnceOnly} false & Protocols 4 to 6: loss also with persistent delivery, after a graceful broker stop and with quorum queues; mechanism open \\ \addlinespace[2pt]
Wolverine (RabbitMQ, Kafka) & .NET & D: confirms or tracking off (tier 3); none under broker kills with both on; tier 4 under database kills & D: expired window only & Protocol 2: three cells without violations; protocol 3: none at the publish point with confirms and tracking; protocol 4: Kafka losses within the dead letters; protocol 7: losses among the dead letters by order \\ \addlinespace[2pt]
Spring Modulith & Java & D: broker kills without correlated confirms (tier 3) & no violation & -- \\ \addlinespace[2pt]
MassTransit (PostgreSQL, SQL Server) $^\dagger$ & .NET & Tier 4: losses within the error-queue depth under database kills and with Serializable isolation & D: inbox off, expired window; U: two effects with ReadCommitted & Protocol 5: the fault-free Serializable cell loses 1432 within the error-queue depth, four duplicate effects (U); protocol 6: no loss in five database-kill runs with the documented retry policy; protocol 7: in the four repeated cells every missing order among its run's dead letters \\ \addlinespace[2pt]
NServiceBus (PostgreSQL, SQL Server) & .NET & Held & Held, except the expired-window cell (D) & -- \\ \addlinespace[2pt]
Rebus & .NET & No verdict: database-kill cell censored & D: at-least-once delivery & Protocol 5: 27 lost in 3 of 5 runs, within the error-queue depth (tier 4); protocol 7: losses among the dead letters by order \\ \addlinespace[2pt]
pg-transactional-outbox & Node.js & Tier 4: messages abandoned after the configured attempts (inferred) & no violation & Protocol 4: no loss and no abandoned inbox row in 10 runs \\

Eventuate Tram, Ecotone & Java, PHP & no violation & no violation & -- \\ \addlinespace[2pt]
Debezium & Java & no violation in the relay cell; consumer cell without a verdict & no violation; the relay republished records after kills, as documented, and the inbox suppressed them & Protocol 2: one valid consumer run; protocol 5: five valid consumer runs; no violations \\ \addlinespace[2pt]
Watermill (NATS JetStream) & Go & no violation in completed cells & no violation in completed cells & -- \\ \addlinespace[2pt]
Dapr & Go & no verdict (family stopped) & no verdict & -- \\
\bottomrule
\end{tabularx}

\end{table}

\begin{table}[!tbp]
\caption{Documented statements behind the three contradictions. Statements are quoted from the claim catalog, whose identifiers are given in parentheses; the catalog gives the URL, the version label the page carries (``label'' below) and the access date. The pages are \cite{CAPStorage,CAPMessaging,CAPRabbitMQ} for CAP and \cite{BrighterOutboxPattern,BrighterOutboxSupport} for Brighter. End point: what the statement promises, which decides the verdict.}

\label{tab:evidence}
\footnotesize
\begin{tabularx}{\linewidth}{@{}P{1.9cm}LP{2.4cm}P{2.8cm}P{2.6cm}P{2.2cm}@{}}
\toprule
\textbf{Finding} & \textbf{Documented Statement} & \textbf{End Point} & \textbf{Condition} & \textbf{Result (Protocol 1)} & \textbf{Verdict} \\
\midrule
CAP, publish point & ``messages must never be lost'' (cap-2), with publisher confirms as the broker option the transport page names (cap-11); label 10.x & no message lost (cap-2), with the broker's confirm as the means (cap-11) & \texttt{PublishConfirms} true; frame withheld before the broker & 45 of 50 killed messages lost, in 5 of 5 runs; none lost in five runs with the frame forwarded & Contradiction, tier 1 \\ \addlinespace[2pt]
CAP, broker kills & ``messages must never be lost'' (cap-2); ``When the broker crashes, connection fails, or an abnormality occurs during message sending, CAP retries the send.'' (cap-3); label 10.x & no message lost; the send is retried when the broker fails & defaults (confirms off) & 1350 of 6000 orders lost, in 5 of 5 runs & Contradiction, tier 2 \\ \addlinespace[2pt]
Brighter, broker kills & ``For this reason, the Outbox pattern offers us guaranteed, at least once delivery. Consumers must be prepared for this.'' (br-1); ``because it keeps trying to send the messages until it succeeds is the recommended approach'' (br-8); no label & delivery to consumers, at least once (br-1); sending until it succeeds (br-8), read as delivered; Brighter stops at the broker's acknowledgment & defaults (transient delivery) & 2945 of 6000 orders lost, in 5 of 5 runs & Contradiction, tier 2 \\
\bottomrule
\end{tabularx}

\end{table}

\subsection{The Guarantee Includes the Transport Configuration}
\label{sec:disc-client}

The outbox moves a message from a database transaction to a broker. In the database half of that move the measured libraries behaved alike, with no loss attributable to the kills at the outbox write, mark or delete. The producer-side losses occurred in the second half, where the library decides that the broker has the message.

The library code and the settings point to three ways in which that decision can be wrong. In the first, which the frame-withholding cells test directly, the frame never reached the broker (CAP and Wolverine at the publish point). In the second, the broker had received the message but had yet to write it to disk. CAP and Wolverine send with confirms off by default, and CAP with confirms on marks a message before the confirm arrives. Their broker-kill losses fit this path, although the records do not show the state of each lost message at the kill. In the third, the broker held the message only in memory because it was sent as transient (Brighter). Persistent delivery reduced Brighter's loss, but loss remained with a graceful broker stop and with quorum queues (protocols 4 to 6). The losses under database kills arise in the consumer's error handling (Section~\ref{sec:disc-errors}).

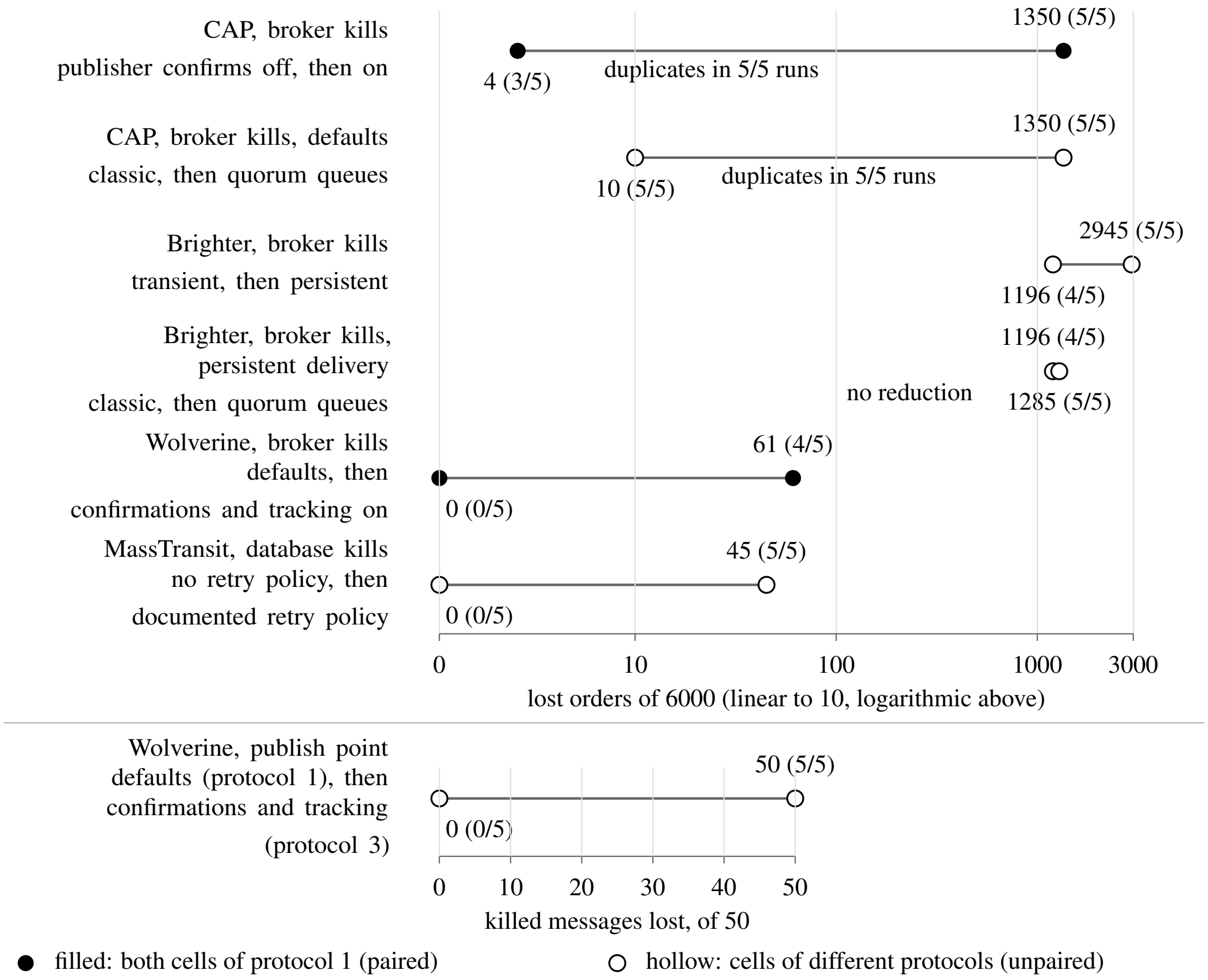
\begin{figure}[!tbp]
\centering
\begin{tikzpicture}[x=1cm,y=1cm]
  \node[anchor=east, align=right, text width=4.40cm] at (4.450, 0.000) {\footnotesize CAP, broker kills \\ publisher confirms off, then on};
  \draw[black!60, line width=0.8pt] (11.916, 0.000) -- (5.780, 0.000);
  \fill[black] (11.916, 0.000) circle (0.09);
  \fill[black] (5.780, 0.000) circle (0.09);
  \node[anchor=south] at (11.916, 0.120) {\footnotesize 1350 (5/5)};
  \node[anchor=north] at (5.780, -0.120) {\footnotesize 4 (3/5)};
  \node[anchor=west] at (6.630, -0.230) {\footnotesize duplicates in 5/5 runs};
  \node[anchor=east, align=right, text width=4.40cm] at (4.450, -1.200) {\footnotesize CAP, broker kills, defaults \\ classic, then quorum queues};
  \draw[black!60, line width=0.8pt] (11.916, -1.200) -- (7.100, -1.200);
  \draw[black, line width=0.6pt, fill=white] (11.916, -1.200) circle (0.09);
  \draw[black, line width=0.6pt, fill=white] (7.100, -1.200) circle (0.09);
  \node[anchor=south] at (11.916, -1.080) {\footnotesize 1350 (5/5)};
  \node[anchor=north] at (7.100, -1.320) {\footnotesize 10 (5/5)};
  \node[anchor=west] at (7.950, -1.430) {\footnotesize duplicates in 5/5 runs};
  \node[anchor=east, align=right, text width=4.40cm] at (4.450, -2.400) {\footnotesize Brighter, broker kills \\ transient, then persistent};
  \draw[black!60, line width=0.8pt] (12.682, -2.400) -- (11.797, -2.400);
  \draw[black, line width=0.6pt, fill=white] (12.682, -2.400) circle (0.09);
  \draw[black, line width=0.6pt, fill=white] (11.797, -2.400) circle (0.09);
  \node[anchor=south] at (12.682, -2.280) {\footnotesize 2945 (5/5)};
  \node[anchor=north] at (11.797, -2.520) {\footnotesize 1196 (4/5)};
  \node[anchor=east, align=right, text width=4.40cm] at (4.450, -3.600) {\footnotesize Brighter, broker kills, \\ persistent delivery \\ classic, then quorum queues};
  \draw[black!60, line width=0.8pt] (11.797, -3.600) -- (11.868, -3.600);
  \draw[black, line width=0.6pt, fill=white] (11.797, -3.600) circle (0.09);
  \draw[black, line width=0.6pt, fill=white] (11.868, -3.600) circle (0.09);
  \node[anchor=south] at (11.797, -3.480) {\footnotesize 1196 (4/5)};
  \node[anchor=north] at (11.868, -3.720) {\footnotesize 1285 (5/5)};
  \node[anchor=east] at (11.018, -3.830) {\footnotesize no reduction};
  \node[anchor=east, align=right, text width=4.40cm] at (4.450, -4.800) {\footnotesize Wolverine, broker kills \\ defaults, then \\ confirmations and tracking on};
  \draw[black!60, line width=0.8pt] (8.875, -4.800) -- (4.900, -4.800);
  \fill[black] (8.875, -4.800) circle (0.09);
  \fill[black] (4.900, -4.800) circle (0.09);
  \node[anchor=south] at (8.875, -4.680) {\footnotesize 61 (4/5)};
  \node[anchor=north west] at (4.850, -4.920) {\footnotesize 0 (0/5)};
  \node[anchor=east, align=right, text width=4.40cm] at (4.450, -6.000) {\footnotesize MassTransit, database kills \\ no retry policy, then \\ documented retry policy};
  \draw[black!60, line width=0.8pt] (8.577, -6.000) -- (4.900, -6.000);
  \draw[black, line width=0.6pt, fill=white] (8.577, -6.000) circle (0.09);
  \draw[black, line width=0.6pt, fill=white] (4.900, -6.000) circle (0.09);
  \node[anchor=south] at (8.577, -5.880) {\footnotesize 45 (5/5)};
  \node[anchor=north west] at (4.850, -6.120) {\footnotesize 0 (0/5)};
  \draw[black!12] (4.900, 0.450) -- (4.900, -6.550);
  \draw[black!12] (7.100, 0.450) -- (7.100, -6.550);
  \draw[black!12] (9.361, 0.450) -- (9.361, -6.550);
  \draw[black!12] (11.621, 0.450) -- (11.621, -6.550);
  \draw[black!12] (12.700, 0.450) -- (12.700, -6.550);
  \draw[black!60] (4.900, -6.550) -- (12.700, -6.550);
  \draw[black!60] (4.900, -6.550) -- (4.900, -6.630);
  \node[anchor=north] at (4.900, -6.670) {\footnotesize 0};
  \draw[black!60] (7.100, -6.550) -- (7.100, -6.630);
  \node[anchor=north] at (7.100, -6.670) {\footnotesize 10};
  \draw[black!60] (9.361, -6.550) -- (9.361, -6.630);
  \node[anchor=north] at (9.361, -6.670) {\footnotesize 100};
  \draw[black!60] (11.621, -6.550) -- (11.621, -6.630);
  \node[anchor=north] at (11.621, -6.670) {\footnotesize 1000};
  \draw[black!60] (12.700, -6.550) -- (12.700, -6.630);
  \node[anchor=north] at (12.700, -6.670) {\footnotesize 3000};
  \node[anchor=north] at (8.800, -7.050) {\footnotesize lost orders of 6000 (linear to 10, logarithmic above)};
  \draw[black!30] (0, -7.550) -- (13.500, -7.550);
  \node[anchor=east, align=right, text width=4.40cm] at (4.450, -8.400) {\footnotesize Wolverine, publish point \\ defaults (protocol 1), then \\ confirmations and tracking \\ (protocol 3)};
  \draw[black!60, line width=0.8pt] (8.900, -8.400) -- (4.900, -8.400);
  \draw[black, line width=0.6pt, fill=white] (8.900, -8.400) circle (0.09);
  \draw[black, line width=0.6pt, fill=white] (4.900, -8.400) circle (0.09);
  \node[anchor=south] at (8.900, -8.280) {\footnotesize 50 (5/5)};
  \node[anchor=north west] at (4.850, -8.520) {\footnotesize 0 (0/5)};
  \draw[black!60] (4.900, -9.050) -- (8.900, -9.050);
  \draw[black!12] (4.900, -8.050) -- (4.900, -9.050);
  \draw[black!60] (4.900, -9.050) -- (4.900, -9.130);
  \node[anchor=north] at (4.900, -9.170) {\footnotesize 0};
  \draw[black!12] (5.700, -8.050) -- (5.700, -9.050);
  \draw[black!60] (5.700, -9.050) -- (5.700, -9.130);
  \node[anchor=north] at (5.700, -9.170) {\footnotesize 10};
  \draw[black!12] (6.500, -8.050) -- (6.500, -9.050);
  \draw[black!60] (6.500, -9.050) -- (6.500, -9.130);
  \node[anchor=north] at (6.500, -9.170) {\footnotesize 20};
  \draw[black!12] (7.300, -8.050) -- (7.300, -9.050);
  \draw[black!60] (7.300, -9.050) -- (7.300, -9.130);
  \node[anchor=north] at (7.300, -9.170) {\footnotesize 30};
  \draw[black!12] (8.100, -8.050) -- (8.100, -9.050);
  \draw[black!60] (8.100, -9.050) -- (8.100, -9.130);
  \node[anchor=north] at (8.100, -9.170) {\footnotesize 40};
  \draw[black!12] (8.900, -8.050) -- (8.900, -9.050);
  \draw[black!60] (8.900, -9.050) -- (8.900, -9.130);
  \node[anchor=north] at (8.900, -9.170) {\footnotesize 50};
  \node[anchor=north] at (6.900, -9.550) {\footnotesize killed messages lost, of 50};
  \fill[black] (0.25, -10.250) circle (0.09);
  \node[anchor=west] at (0.45, -10.250) {\footnotesize filled: both cells of protocol 1 (paired)};
  \draw[black, line width=0.6pt, fill=white] (6.90, -10.250) circle (0.09);
  \node[anchor=west] at (7.10, -10.250) {\footnotesize hollow: cells of different protocols (unpaired)};
\end{tikzpicture}

\caption{Loss before and after the change of one setting. Each row joins the lost orders of two cells, with the runs with loss out of the valid runs in parentheses. The upper part counts the lost orders of 6000 per cell under broker or database kills, on an axis that is linear up to 10 and logarithmic above. The lower part counts the killed messages that were lost, of 50, at Wolverine's publish point. Filled markers join two cells of protocol 1, which share the host and the seeds; open markers join cells of different protocols, which is an unpaired comparison. The values are those of Section~\ref{sec:results}.}
\label{fig:setting}
\end{figure}

Figure~\ref{fig:setting} shows what the tested setting changes did to the loss, and the following percentages give the size of each change with its counts. For Wolverine, confirmations and tracking together removed the loss: under broker kills 61 of 6000 orders (1.0\%) were lost with the defaults and none with both settings, and at the publish point 50 of 50 killed messages against none. For Brighter, persistent delivery lowered the loss under broker kills by 59\%, from 2945 of 6000 orders (49.1\%) to 1196 (19.9\%), and quorum queues left it at that level (1285 orders, 21.4\%). For CAP under broker kills, the loss was 1350 of 6000 orders (22.5\%) with confirms off, 4 (0.07\%) with confirms on, and 10 (0.17\%) with the defaults on quorum queues. The CAP figures are no measure of safety. With confirms on, duplicate effects appeared in every run, the cause of the difference is open (Section~\ref{sec:threats}), and the tier-1 finding shows that this setting does not make CAP wait for the confirm. The percentages describe the tested cells of five runs, and only those within protocol 1 are paired.

A transport setting governs each of these cases: for RabbitMQ, the delivery mode, publisher confirms and, since version 7 of the .NET client, confirmation tracking. The guarantee that an outbox offers is therefore conditional on transport settings that the outbox documentation often leaves unnamed, as Das finds for NATS JetStream consumer settings~\cite{Das2026}. Our results extend that view to the producer side and to RabbitMQ.

How the same behavior is classified depends on the documentation. Version 7 of RabbitMQ.Client separates enabling publisher confirmations on a channel from tracking them, and only tracking makes a publish call await the broker's confirm. CAP enables only the first, offers no option for the second and states that messages must never be lost, so its loss with confirms on is a defect (tier 1). Wolverine exposes both options, defaults both to off and documents that both are needed, so the same client semantics give it a documented limitation (tier 3), although its RabbitMQ page also suggests that confirms alone are enough. Brighter and CAP state guarantees that their defaults fail to meet, and Spring Modulith's description of its registry reads as a guarantee that the Spring AMQP documentation qualifies (Sections~\ref{sec:res-defaults} and~\ref{sec:res-documented}). A reader who relies on the outbox page alone would overestimate the guarantee of any of these libraries.

Library maintainers who upgrade a transport client need to check that a confirm path that blocked before the upgrade still blocks. A crash-point test of the kind used here can check this, because a frame lost before the broker accepts it is the case that separates a publish that awaits the confirm from one that returns early. On Kafka the same libraries kept every message at the corresponding point in five runs each (Section~\ref{sec:res-held}). This result is consistent with the Kafka client that both libraries use: its produce call completes with the broker's delivery report, and its default acknowledgment setting waits for all in-sync replicas \cite{ConfluentKafkaProducer,LibrdkafkaConfiguration}. This comparison was planned as exploratory, and it shows that at the tested producer-send point the same library lost messages on one transport and none on the other.

\subsection{Error Handling Can Leave Delivered Messages Without a Business Effect}
\label{sec:disc-errors}

Nine of the nineteen loss cells in Table~\ref{tab:lossy} are in tier 4. In these cells the message reached the consumer, whose processing failed, mostly with a transient database error. The library's default error handling then moved the message to an error queue (MassTransit and Wolverine), dropped it (Brighter) or, by inference, abandoned it after its attempts (pg-transactional-outbox). The losses on the error-queue path were matched to the dead letters by count in protocol 1 and by order in the repeated runs of protocol 7. From the application's point of view the effect is missing, so the oracle correctly reports loss; from the operator's point of view, the message is recoverable from an error queue in two of these four libraries.

We report these cases separately because the remedy differs. A loss in transit calls for a transport setting; a dead-lettered message calls for a retry policy for transient errors, which the protocol 1 subjects left unconfigured, and for an operator process for the error queue. With the retry policy of its documentation, MassTransit kept every order in the five database-kill runs of protocol 6, against 45 lost orders of 6000 (0.75\%) without it in protocol 1 (Section~\ref{sec:res-protocol6}, Figure~\ref{fig:setting}). An error queue is also a poor count of the loss: in the two Serializable cells of protocol 7, about three quarters of the distinct orders in the error queue (75.9\% and 76.4\%) had already taken effect (Figure~\ref{fig:deadshare}).

The MassTransit Serializable arm shows how a setting chosen for safety can increase loss. Serializable isolation on PostgreSQL turns concurrent inbox transactions into serialization failures. With the default error handling and no retry policy, the messages of these transactions move to the error queue, even in fault-free runs. A later MassTransit documentation page describes Serializable as the default isolation level \cite{MassTransitOutboxConfig}. Users who adopt that default therefore need a retry policy for serialization failures. The study tested the documented retry policy under database kills at the default isolation level.

\subsection{Implications for Dependable Services and Practice}
\label{sec:disc-assurance}

The results bear on how a delivery guarantee can be assured for a system built from off-the-shelf parts. For the users of an Internet service, a lost message is an order that the service accepted but that never takes effect downstream, and a duplicate effect is an order processed twice. First, the guarantee belongs to a configuration of the whole system. In the tested cells the outcome changed with the delivery mode in Brighter, with publisher confirms and confirmation tracking in Wolverine, with publisher confirms and the queue type in CAP, and with the consumer's retry policy in MassTransit. The confirm comparisons of Wolverine and CAP under broker kills are between arms of protocol 1, and the other comparisons are unpaired, across protocols (Section~\ref{sec:res-protocol6}). The losses arose at the interface between the library and the broker and at the interface between the consumer and its error handling. A check of either side alone misses an inconsistency of this kind, much as verification across separately analyzed models can reveal system-level inconsistencies that each analysis on its own misses \cite{Dunbar2024}.

A dependability argument therefore has to name these settings and policies as well as the library and its version. It also has to state the end point that it claims: acceptance by the broker, a business effect at the consumer, or completion without an operator's action. On RabbitMQ, the tested settings that reduced or removed loss were persistent delivery, publisher confirms and, with version 7 of the .NET client, confirmation tracking. Practitioners should check that the library actually waits for the confirm. These settings were insufficient for Brighter, which still lost messages with persistent delivery, so a deployment needs a test of its own. A stronger isolation level needs its own retry policy.

Second, the guarantee changes over the lifecycle. Version 7 of the RabbitMQ .NET client changed what enabling publisher confirmations means (Section~\ref{sec:disc-client}), and in fault-free runs MassTransit 8.5.12 drained 43 times more slowly than 8.3.7. An upgrade of one part can thus change a property of the whole, so conformance tests of this kind belong in the regression tests that run at each upgrade. Library maintainers can state the transport conditions of the outbox guarantee on the outbox page itself and test the confirm path with a lost frame.

Third, the observer has to stand outside the system. The ledgers record what the producer committed and what the consumer applied, and they lie outside the libraries' state. The controls show that the oracle detects the violations it is meant to detect. A measurement based on the components' own state would have missed the CAP losses, because CAP marked those messages as succeeded in its outbox table. Likewise, the depth of an error queue overstated loss in six of the seven cells of protocol 7, whose queues also held orders that had taken effect. The operator therefore has to monitor the error queue or failed-state table as part of the delivery guarantee, and to reconcile its dead letters with the effects by order before replaying them. For researchers, a ledger oracle independent of the library, with controls for each subject, makes such measurements comparable across platforms.

\FloatBarrier
\section{Threats to Validity}
\label{sec:threats}

\subsection{Internal Validity}

\paragraph{Crash Points and Process Crashes.}

A pre-forward crash point models a message lost in transit or a host failure (Section~\ref{sec:faultmodel}). Under the post-forward variant, CAP and Wolverine kept every message, so the tier-1 CAP finding and the Wolverine publish-point losses are transit-loss results. Their rates hold for a withheld frame, and how often a crash in operation leaves a frame unsent was outside the measurement.

\paragraph{Pattern Matching and Schedules.}

Crash points match SQL text, AMQP method identifiers and Kafka request types. A change in a library's SQL can make a pattern miss, so every run records match and fire counts, and a run that fires fewer times than its cell's crash limit is invalid. The schedule is a design choice and can interact with batching, as for three Wolverine crash points that were rerun in protocol 2 (Section~\ref{sec:res-censored}). The proxies require plaintext connections, so Transport Layer Security is disabled for PostgreSQL, unlike typical deployments.

\paragraph{Harness Artifacts.}

Pilot runs exposed three artifacts: a dead process could own unhandled work while the run looked settled, an application could survive the harness and keep consuming, and a consumer baseline could be taken before a consumer attached. The harness guards against each of them. The closing drain counts owned rows, the harness checks for stray consumers before and after each run, and the baseline waits for consumers to settle. The redelivery indicator differs in source and meaning between subjects (Section~\ref{sec:oracle}), so the oracle counts the effect rows of each order and treats the indicator and the message identifier as diagnostics. In official runs, the reading of consumer groups caused the harness errors of a Debezium cell and a Wolverine Kafka run (Sections~\ref{sec:res-censored} and~\ref{sec:res-v2}).

\paragraph{Subject Changes.}

Two subject-side changes narrow what their controls measure. The Eventuate Tram outbox-off control bypasses the library's relay and uses the subject's direct send; the Wolverine Kafka outbox-off control uses the inline send, so that it removes the outbox while the send buffer stays in place.

\paragraph{Censoring and the Quiescence Rule.}

A loss verdict requires quiescence, so the four censored cells give observed counts (Section~\ref{sec:res-censored}). Protocol 5 reran the MassTransit and Rebus cells to quiescence (Section~\ref{sec:res-protocol5}).

The Dapr family stopped because one of its controls stayed short of quiescence. In one observed stall, the producer sidecar left deliveries unacknowledged after a database outage until the drain limit. The sidecar logged no reason, and the link to the outage rests on timing, so the cause remains open. Dapr's producer-sidecar control also needed a pause before it could produce loss, and the Dapr results are therefore descriptive.

\paragraph{Protocols after the Freeze.}

Protocol 2 was added after protocol 1 was frozen, so its cells could have been chosen after their outcomes were seen. They were chosen because firing shortfalls or harness errors had left them without a protocol 1 verdict (Section~\ref{sec:versions}). Their verdict rules are those of protocol 1, and every protocol 1 verdict stands as recorded. The cells of protocols 3 to 7 were chosen after the protocol 1 results were seen and are therefore exploratory. Their predictions were frozen before their official runs, and they are reported separately. Each freeze is a commit in the study's repository, so its timing rests on the commit history and on the run records (Table~\ref{tab:freeze}).

\paragraph{Open Mechanisms.}

Three mechanisms remain open. At CAP's publish point with confirms on, 45 of 50 kills left a missing order. The run record holds no count of republished orders, so the fate of the other five killed messages is unknown. Under broker kills in protocol 5, CAP lost 1398 orders with confirms off and 6 with confirms on. The code and the sampled broker counters leave this difference unexplained, because the samples lag the kill. Brighter with persistent delivery lost messages under broker kills with classic and with quorum queues and under a graceful broker stop. The producer code rules out an early success mark (Section~\ref{sec:res-protocol5}), and the records establish no other cause, so Brighter's loss is reported as measured with its mechanism open.

\subsection{Construct Validity}

\paragraph{What the Oracle Sees.}

The oracle reads the effects that the application records and leaves the library's bookkeeping aside. It is sound for the outcomes it defines under the assumptions of Section~\ref{sec:oracle}, and incomplete beyond them. A message published for an uncommitted transaction that never takes effect leaves no trace in either ledger, so the phantom check covers observed effects. The controls seed loss and duplication, and a unit test of the artifact exercises the phantom check with a constructed effect. The absence of violations in a cell holds for the crash points and schedules tested. Unattributed violations are excluded from per-kill rates and reported separately.

\paragraph{Error Queues and the Quiescence Check.}

The quiescence check reads the error queues of NServiceBus and Rebus and leaves out those of MassTransit, Brighter, CAP and Wolverine, whose error state the loss-subclass layer reads after the run (Section~\ref{sec:quiescence}). The difference left two Rebus database-kill runs undecided (Section~\ref{sec:res-censored}) and changed no other verdict. No counted loss of NServiceBus or Rebus is in its error queue, and protocol 5 reran the Rebus cell to quiescence with the check of the other four libraries.

\paragraph{Loss Subclasses.}

\begin{figure}[!tbp]
\centering\begin{tikzpicture}[x=1cm,y=1cm]
  \node[anchor=east, align=right, text width=5.00cm] at (5.050, 0.000) {\footnotesize MassTransit (.NET), database kills};
  \fill[black!70] (5.350, -0.220) rectangle (9.462, 0.220);
  \fill[black!20] (9.462, -0.220) rectangle (10.050, 0.220);
  \node[anchor=west] at (10.250, 0.000) {\footnotesize 7 $|$ 1, $n$ = 8};
  \node[anchor=east, align=right, text width=5.00cm] at (5.050, -0.900) {\footnotesize MassTransit (.NET, SQL Server), \\ database kills};
  \fill[black!70] (5.350, -1.120) rectangle (8.483, -0.680);
  \fill[black!20] (8.483, -1.120) rectangle (10.050, -0.680);
  \node[anchor=west] at (10.250, -0.900) {\footnotesize 4 $|$ 2, $n$ = 6};
  \node[anchor=east, align=right, text width=5.00cm] at (5.050, -1.800) {\footnotesize MassTransit (.NET), publish point, \\ Serializable};
  \fill[black!70] (5.350, -2.020) rectangle (6.484, -1.580);
  \fill[black!20] (6.484, -2.020) rectangle (10.050, -1.580);
  \node[anchor=west] at (10.250, -1.800) {\footnotesize 823 $|$ 2589, $n$ = 3412};
  \node[anchor=east, align=right, text width=5.00cm] at (5.050, -2.700) {\footnotesize MassTransit (.NET), outbox delete, \\ Serializable};
  \fill[black!70] (5.350, -2.920) rectangle (6.459, -2.480);
  \fill[black!20] (6.459, -2.920) rectangle (10.050, -2.480);
  \node[anchor=west] at (10.250, -2.700) {\footnotesize 803 $|$ 2599, $n$ = 3402};
  \node[anchor=east, align=right, text width=5.00cm] at (5.050, -3.600) {\footnotesize Wolverine (.NET), database kills};
  \fill[black!70] (5.350, -3.820) rectangle (7.914, -3.380);
  \fill[black!20] (7.914, -3.820) rectangle (10.050, -3.380);
  \node[anchor=west] at (10.250, -3.600) {\footnotesize 12 $|$ 10, $n$ = 22};
  \node[anchor=east, align=right, text width=5.00cm] at (5.050, -4.500) {\footnotesize Wolverine (.NET, Kafka), \\ database kills};
  \fill[black!70] (5.350, -4.720) rectangle (8.965, -4.280);
  \fill[black!20] (8.965, -4.720) rectangle (10.050, -4.280);
  \node[anchor=west] at (10.250, -4.500) {\footnotesize 30 $|$ 9, $n$ = 39};
  \node[anchor=east, align=right, text width=5.00cm] at (5.050, -5.400) {\footnotesize Rebus (.NET), database kills, \\ error queue not counted as pending};
  \fill[black!70] (5.350, -5.620) rectangle (10.050, -5.180);
  \node[anchor=west] at (10.250, -5.400) {\footnotesize 20 $|$ 0, $n$ = 20};
  \fill[black!70] (5.350, -6.900) rectangle (5.600, -6.700);
  \node[anchor=west] at (5.750, -6.800) {\footnotesize distinct orders missing at the consumer (lost)};
  \fill[black!20] (5.350, -7.350) rectangle (5.600, -7.150);
  \node[anchor=west] at (5.750, -7.250) {\footnotesize distinct orders that had taken effect};
  \node[anchor=west] at (5.350, -7.800) {\footnotesize lost $|$ effect, $n$ = distinct orders in the error queues};
\end{tikzpicture}

\caption{Distinct orders among the dead letters of the seven cells of protocol 7, split into the orders that were missing at the consumer and the orders that had taken effect. Each bar spans all distinct orders among the dead letters of its cell, summed over the valid runs. The values are those of Table~\ref{tab:deadletters}.}
\label{fig:deadshare}
\end{figure}
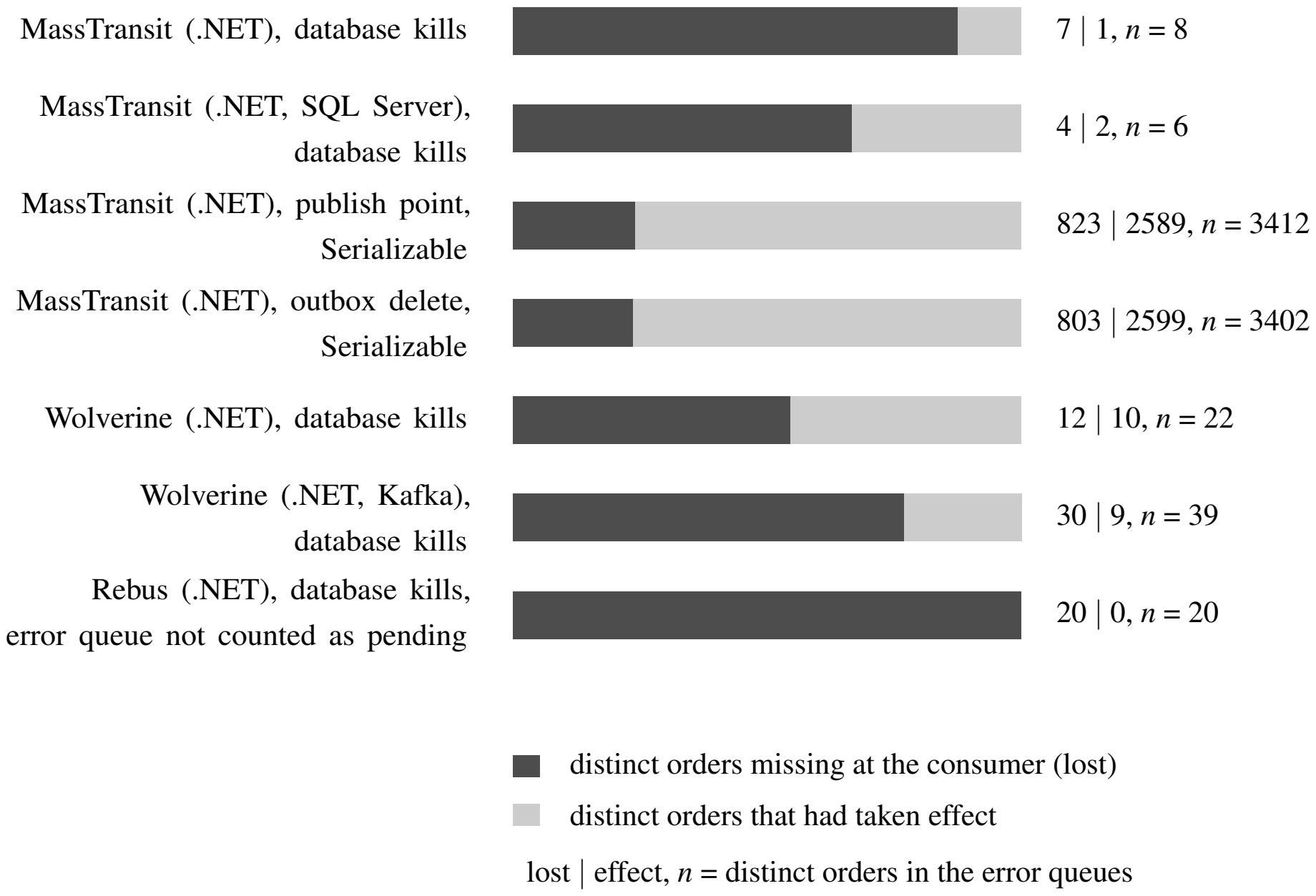

In protocol 1, subclass counts come from queue depths, table states and logs, without matching message identifiers. Dead-lettered counts are therefore upper bounds and marked-succeeded counts lower bounds. For seven cells, protocol 7 adds the match of each loss to the dead letters by order (Section~\ref{sec:res-protocol7}). Figure~\ref{fig:deadshare} shows why a count is only a bound. In six of the seven cells the error queue also held orders that had taken effect, from one of eight distinct orders in MassTransit's database-kill cell to about three quarters in its two Serializable cells. For libraries that delete outbox rows on success, a marked-succeeded loss looks the same as a silent one. For pg-transactional-outbox, the protocol 1 record lacks an abandoned-inbox count, so its subclass is inferred from the library's code, and its losses did not recur in protocol 4.

\paragraph{Settings Read from Code.}

Delivery mode, publisher confirms and confirmation tracking are taken from the subject code and configuration, and the library code was read at the pinned versions. The records hold no per-message settings, so a setting that a library overrides at run time would escape them. The Wolverine channel settings are an exception, because the library logs them at start-up, and the log confirms the configured values.

\paragraph{Documentation Versions.}

Classification depends on documentation text and versions, and the claim catalog records the version label and access date of each quotation. The guarantee statements behind the NServiceBus and Spring Modulith verdicts come from documentation labeled 10.x and 2.1.x \cite{NServiceBusOutbox,SpringModulithEvents}, which covers the pinned 10.2.9 and 2.1.2. The error-handling pages read for their loss subclasses describe NServiceBus core 9 and Spring Modulith 2.1.1. The MassTransit pages read are unversioned or carry a version 9 notice, while the subject pins 8.5.12, and the reference for 8.5.12 is its code. The two Brighter pages behind its contradiction state no version, while other pages of the same documentation are labeled for version 10. The MassTransit and Brighter verdicts are bounded by these gaps, and Table~\ref{tab:rq3} marks them.

The statements about RabbitMQ semantics rest on the documentation of version 4.1, read from its source files \cite{RabbitMQConfirms,RabbitMQQueues}, and on the client library code. The verdicts were assigned once, against the quoted text and the rule of Section~\ref{sec:reporting}. No second rater classified the claims independently, so a borderline case between a documented limitation and a contradiction may be read differently. The Brighter verdict depends on the end point read into its statements. Under the narrowest reading, success at the broker's acknowledgment, the delivery statement alone is contradicted (Table~\ref{tab:evidence}).

\subsection{Statistical Conclusion Validity}

Intervals are computed per cell and per violation type, without correction for the number of cells. Per-kill intervals pool the kills of a cell's five runs and treat them as independent, although kills within a run share one process history. They may therefore be too narrow, and the run-level counts are reported beside them. A per-kill rate is the realized rate under the kill schedule of its cell, in which the proxy fires at predefined matches, and it gives no estimate of a loss probability in operation. The results are descriptive per cell, and no omnibus test is claimed.

With five runs, a cell free of violations leaves a 95\% upper limit of 0.522 on the run-level violation probability, and 50 kills cannot resolve rates of a few percent (Section~\ref{sec:stats}). The four cells with a lower crash limit have 15 or 5 kills and bound their per-kill rates even less tightly. The strongest findings rest on 5 of 5 runs and on per-kill rates near one. Their direction is clear, while small differences between libraries stay unresolved.

\subsection{External Validity}

\paragraph{Single Instances.}

Each broker and database runs as one instance, and no cluster, replica or failover configuration is measured. A broker restart in a replicated deployment may keep messages that a single node loses, especially for quorum queues or replicated streams. Protocol 6 measured quorum queues on a single node (Section~\ref{sec:res-protocol6}), so the broker-kill results describe single-node deployments.

\paragraph{Scope of Faults, Workload and Subjects.}

Network partitions, injected latency, injected handler exceptions, security attacks and several consumer instances are out of scope. The workload has one producer, one consumer and a single order shape. The configuration space is bounded by the arms in Table~\ref{tab:configs}, and one exploratory cell (protocol 6) configures a consumer retry policy, under database kills with the default isolation level. The subjects are a purposive sample in which six of the thirteen run on .NET and the number of cells differs between subjects. The results therefore describe these libraries and give no survey of the ecosystem. The share of loss cells per tier follows from the cells of the design and does not estimate how often each cause occurs in deployments. A result for one version has to be measured again before it is carried to another.

\paragraph{Two Hosts and Two Architectures.}

The 169 cells that are not SQL Server cells run on an arm64 virtual machine with two shared OCPUs, and the 16 SQL Server cells run on an x86-64 host. Each subject runs on a single host. A difference between the SQL Server subjects and the others can reflect the host and architecture as well as the database, and the design leaves these factors confounded. Timing results are compared within a host. The timing calibration was made on an x86-64 machine. Before the freeze, pilots on the arm64 host checked the control violations and the drain behavior with the calibrated settings, and they led to a pause of 300~ms in two Dapr sidecar controls. Protocol 7 ran on an x86-64 cloud host. Its loss counts differ from those of its source cells, for example 7 against 45 missing orders in MassTransit's database-kill cell on PostgreSQL, which is consistent with a dependence on timing and host. It therefore matches losses to dead letters within each run, and its counts are not compared with earlier protocols.

\subsection{Reproducibility}

Documentation pages change, so the claim catalog records quotations and access dates. A pinned digest can stop resolving. The records of every official Debezium run store the server image ID \texttt{sha256:4ca8cf792df5\ldots}, built from the pinned base image \texttt{sha256:cc324cb4\ldots}. The link between the two images rests on a comparison of image layers, and the pin is kept. Because the base digest now returns 404 from its registry, the image was exported from the run host's cache and archived with its SHA-256, and it is available from the corresponding author on request.

\section{Conclusions}
\label{sec:conclusion}

We measured whether thirteen transactional outbox and inbox libraries keep their documented delivery guarantees under process, broker, database and relay crashes. The oracle stood outside the libraries and detected the seeded violation in every valid control run. Every observed effect belonged to a committed order, and most duplicate effects matched a documented limitation. Two findings are central. With its publisher-confirm setting on, CAP still marks a message as succeeded before the broker's confirmation, so messages whose frame never reached the broker were lost while recorded as published (45 of 50 killed messages in the tested cell). In follow-up runs of seven dead-letter loss cells, every missing order was among the dead letters of its run. In six of the seven cells, the error queue also held orders that had already taken effect, about three quarters of the distinct orders in the queue in two of them, so its depth overstated the loss.

For the dependability of cloud and microservice applications, the guarantee of an outbox library belongs to the configuration of the composed system, including transport settings, error handling and versions. Documentation that omits these conditions overstates it, as the contradictions in CAP and Brighter show, and the guarantee has to be checked again when a part changes. The results give practitioners the settings to check and a test to run on their own deployment, maintainers a located defect with a regression test for it, and researchers a harness, an oracle and run records that can be reused. Future work can extend the measurements to replicated brokers, network partitions, adversarial faults and a systematic exploration of crash points. In the three libraries tested for it, a message redelivered after the deduplication window was applied again. A deliberately replayed message may be applied in the same way, which the study did not test. Future work can also record the publish, confirm and delivery frames of each message at the proxies, so that each lost message can be placed at the producer, the broker or the consumer.

\paragraph{Author Contributions.} Conceptualization, S.H. and İ.B.; methodology, S.H. and İ.B.; software, S.H.; validation, S.H., A.A. and İ.B.; formal analysis, S.H. and A.A.; investigation, S.H.; resources, İ.B.; data curation, S.H.; writing---original draft preparation, S.H.; writing---review and editing, A.A. and İ.B.; visualization, S.H. and A.A.; supervision, A.A. and İ.B. All authors have read and agreed to the published version of the manuscript.

\paragraph{Funding.} This research received no external funding. The APC was funded by Sakarya University.

\paragraph{Institutional Review Board Statement.} Not applicable.

\paragraph{Informed Consent Statement.} Not applicable.

\paragraph{Data Availability Statement.} The harness, the subject applications, the cell files, the pre-registrations, the run records and the scripts that regenerate the tables and figures built from the records are deposited in Zenodo as the study's artifact~\cite{Har2026}: \url{https://doi.org/10.5281/zenodo.24441360}. The broker and application logs of each run are archived with their SHA-256 values and are available from the corresponding author on request.

\paragraph{Conflicts of Interest.} The authors declare no conflicts of interest.

\end{document}